\documentclass[letterpaper]{article} 
\usepackage{aaai2027}  
\usepackage[hyphens]{url}  
\usepackage{graphicx} 
\usepackage{natbib}  
\usepackage{caption} 
\usepackage{algorithm}
\usepackage{algorithmic}

\usepackage{newfloat}
\usepackage{listings}
\DeclareCaptionStyle{ruled}{labelfont=normalfont,labelsep=colon,strut=off} 
\floatstyle{ruled}
\newfloat{listing}{tb}{lst}{}
\floatname{listing}{Listing}

\usepackage{booktabs}
\usepackage{multirow}
\usepackage{amsmath}
\usepackage{amssymb}

\nocopyright

\title{ACMAudio: Navigating Reference-Induced Desynchronization in Audio-Conditioned Video-to-Audio Generation}
\author{
    Insung Lee\textsuperscript{\rm 1},
    Minsu Kang\textsuperscript{\rm 2},
    Taeyoung Jeong\textsuperscript{\rm 1},
    HaeJun Yoo\textsuperscript{\rm 1},
    Namhyun Cho\textsuperscript{\rm 1,\rm 2},
    Du-Seong Chang\textsuperscript{\rm 1}\corresponding,
    Myoung-Wan Koo\textsuperscript{\rm 1}\corresponding
}
\affiliations{
    \textsuperscript{\rm 1}Sogang University, Republic of Korea\\
    \textsuperscript{\rm 2}NC AI Co., Ltd, Republic of Korea\\
    \{dlstjd6474, john428, judejiwoo, dschang, mwkoo\}@sogang.ac.kr,
    \{mskang, cnh2769\}@ncsoft.com
}

\begin{document}

\maketitle

\begin{abstract}
Video-to-audio (V2A) generation has recently been extended to accept a reference audio, aiming to synthesize sound that follows the video while resembling the given reference. However, existing audio-conditioned V2A (AC-V2A) models inject the reference through representations that are semantically impoverished or not natively aligned with the other conditioning modalities, and allocate it only a marginal share of the joint attention. We address both issues by building on $PE_{AV}$, a foundation encoder family contrastively trained over video, audio, and text. We replace MMAudio's CLIP-based features with mutually aligned $PE_{AV}$ features and reallocate the attention budget wasted on padded text tokens to an expanded reference stream, aggregated by a Q-Former-style Adaptive Token Resampler. We further identify Reference-Induced Desynchronization (RID), where injecting a reference degrades audio--visual synchronization, and show that it reflects an adherence--synchronization trade-off governed by the reference's token budget in the joint attention. Validated against this trade-off, our design choices trace a Pareto frontier. The resulting model, ACMAudio, adopts its adherence-maximal point, whose synchronization nevertheless matches or exceeds all reference-conditioned baselines and remains the most stable across reference conditions. ACMAudio attains the best results on most metrics on FoleyBench and VGGSound-test in reference-conditioned scenarios, and a human study confirms its practical effectiveness.
\end{abstract}

\begin{links}
    \link{Code}{https://github.com/inseong00/ACMAudio}
    \link{Project page}{https://inseong00.github.io/ACMAudio}
\end{links}

\section{Introduction}
Video-to-audio (V2A) generation has attracted substantial attention, with recent models demonstrating impressive performance in synthesizing audio that is both semantically and temporally aligned with the input video~\cite{cheng2025mmaudio,shan2025hunyuanvideo,tian2025audiox, hyun2026pavas}. Beyond video, these models also offer controllability through text.
More recently, several approaches have strengthened text controllability over the generated audio, though this controllability often trades off against temporal alignment with the video~\cite{benita2025cafa, lee2026counterflow}.

\begin{figure}[t]
\centering
\includegraphics[width=0.9\columnwidth]{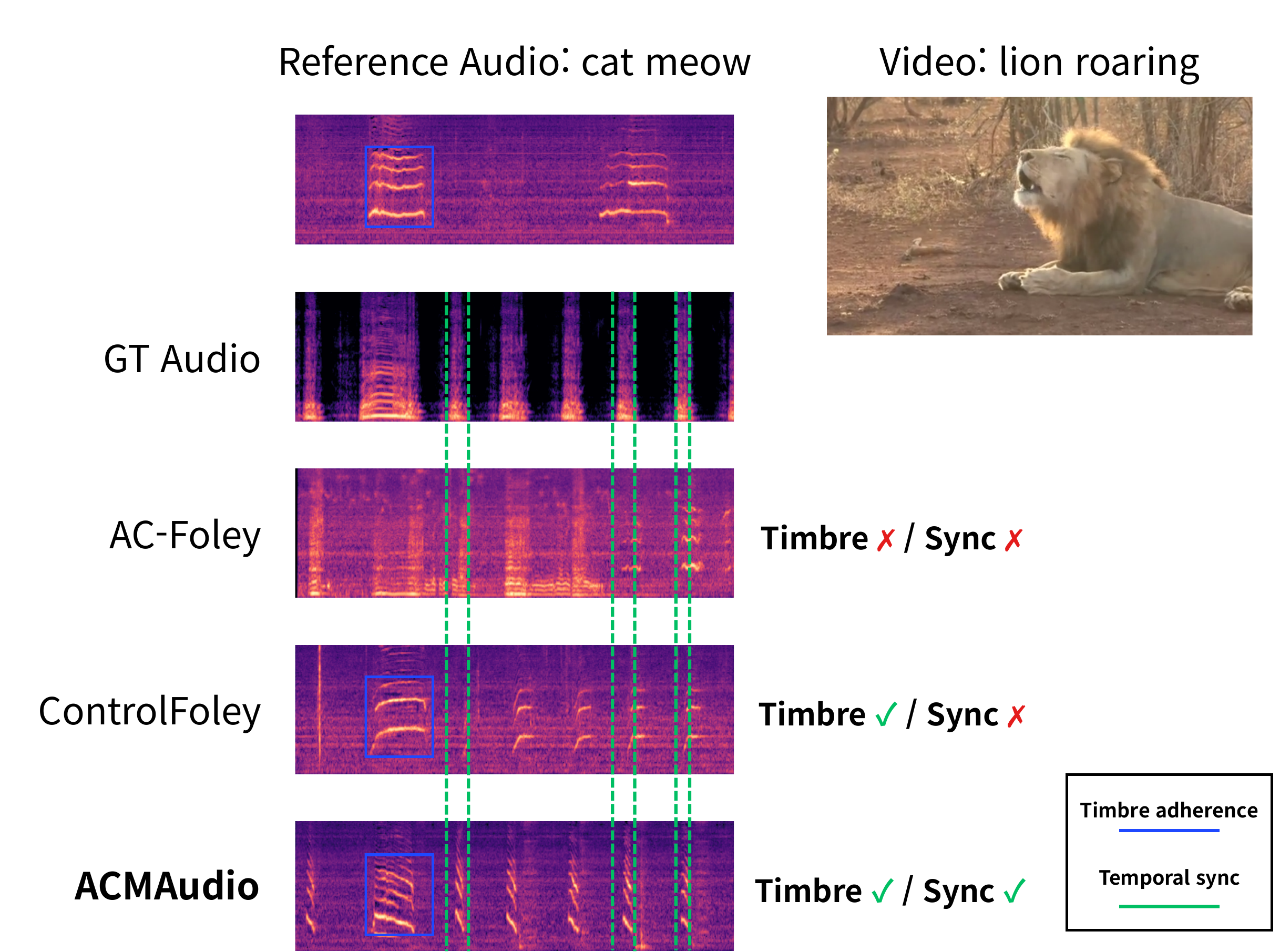}
\caption{Dubbing a lion-roaring video with a cat's meow as the reference. Green dashed lines mark the visual event onsets (from the GT audio); blue boxes mark the reference's harmonic timbre pattern. AC-Foley captures neither, and ControlFoley transfers the timbre but drifts off the visual onsets, which we term Reference-Induced Desynchronization. ACMAudio places meow-timbre events precisely on the onsets, adhering to the reference while staying synchronized.}
\label{fig:intro}
\end{figure}

Another line of work conditions V2A generation not only on text but also on a reference audio, aiming to generate audio that resembles the given reference~\cite{chen2025video, fang2026ac, yang2026controlfoley}. This audio-conditioned V2A (AC-V2A) setting is highly practical: in real-world Foley production, a sound designer frequently wishes to transfer the character of an existing sound onto a new video. However, injecting reference audio information into a V2A backbone remains an open problem: existing models deliver the reference either through semantically impoverished representations kept outside the joint attention~\cite{fang2026ac}, or through a single token from an encoder pre-trained separately from the other conditioning modalities, leaving their mutual alignment to be learned during generation training while the reference is dwarfed by the text stream~\cite{yang2026controlfoley}.

To address both issues, we introduce ACMAudio, an AC-V2A model built upon $PE_{AV}$~\cite{vyas2026pushing}, a foundation encoder family contrastively trained over video, audio, and text. Conditioning on encoders that are mutually aligned by construction removes the need to reconcile heterogeneous embedding spaces within the generation model. On top of this, we redesign the token budget of the multimodal transformer, reducing the attention budget wasted on padded text tokens and reallocating it to an expanded reference-audio stream.

We further identify a recurring failure mode of existing AC-V2A models: injecting a reference audio degrades the temporal alignment between the generated audio and the video. We term this phenomenon Reference-Induced Desynchronization (RID, Figure~\ref{fig:intro}). Our ablations show that it reflects a trade-off between reference adherence and synchronization, governed by the reference's token budget in the joint attention. We therefore evaluate every design choice on both axes. Conditioning through $PE_{AV}$ reaches operating points on the adherence–synchronization plane that Pareto-dominate the non-aligned alternative. Separately, a Q-Former~\cite{li2023blip}-style Adaptive Token Resampler (ATR), which aggregates the reference through learnable queries, improves adherence and synchronization together over linear resampling with retrieved references, a Pareto improvement. Among these Pareto-optimal configurations, ACMAudio adopts the adherence-maximal one.

Our contributions are summarized as follows:
\begin{itemize}
    \item We identify Reference-Induced Desynchronization (RID), a
    failure mode of AC-V2A models where injecting a reference audio
    degrades audio--visual synchronization.
    \item We build ACMAudio on the tri-modally aligned $PE_{AV}$ encoders with an expanded reference stream aggregated by an Adaptive Token Resampler. Ablations confirm that these choices trace a Pareto frontier on the adherence--synchronization plane, and we adopt its adherence-maximal point, which still matches or exceeds all reference-conditioned baselines in synchronization.
    \item Consequently, ACMAudio attains the best results on most metrics on FoleyBench and VGGSound-test under reference-conditioned scenarios, with the most stable synchronization across reference conditions. A human study further corroborates its practical effectiveness.
\end{itemize}

\section{Related Work}

\subsection{Video-to-Audio Generation}
MMAudio~\cite{cheng2025mmaudio} established a strong V2A framework that feeds CLIP~\cite{radford2021learning} features and Synchformer~\cite{iashin2024synchformer} features into a stack of MMDiT~\cite{esser2024scaling} and DiT~\cite{peebles2023scalable} blocks, generating audio latents via flow matching~\cite{lipmanflow}. Built on these pre-trained representations, MMAudio succeeded in generating audio that is both semantically and temporally aligned with the input video. 
Hunyuan-VideoFoley~\cite{shan2025hunyuanvideo} scaled this architecture with deeper blocks and substantially more training data. It further employed REPA~\cite{yurepresentation} to directly align intermediate features with the representation of the target audio, improving audio fidelity and semantic relevance.

\subsection{Audio-Conditioned Video-to-Audio Generation}
While text controllability offers semantic-level control over V2A generation~\cite{benita2025cafa, lee2026counterflow}, a reference audio can specify the desired acoustic character directly. MultiFoley~\cite{chen2025video} supports reference audio alongside text and video controls but has no public code or checkpoints. We therefore focus on two recent works with public implementations~\cite{fang2026ac, yang2026controlfoley}.

AC-Foley~\cite{fang2026ac} conditions the MMAudio architecture on pooled VAE~\cite{kingma2013auto} latents of the reference through a two-stage masking strategy. However, VAE latents are optimized for compression and reconstruction and carry only partial semantic content~\cite{liu2024audioldm}, which limits how much of the reference this pathway can deliver.

ControlFoley~\cite{yang2026controlfoley} injects the reference through a global timbre condition~\cite{copet2023simple} and a single CLAP~\cite{elizalde2023clap, wu2023large} token in the joint attention. The remaining conditions come from CLIP and CAV-MAE-ST features (the latter trained for audio--video alignment), with a REPA objective on the global condition for robustness under modality dropout. However, these encoders are at best pre-trained in pairs, each aligned to a subset of the modalities but not to one another. Their mutual alignment must therefore be learned during generation training. In contrast, we condition on encoders jointly pre-trained for cross-modal alignment, so alignment is established before generation training begins.

\begin{figure*}[t]
\centering
\includegraphics[width=\textwidth]{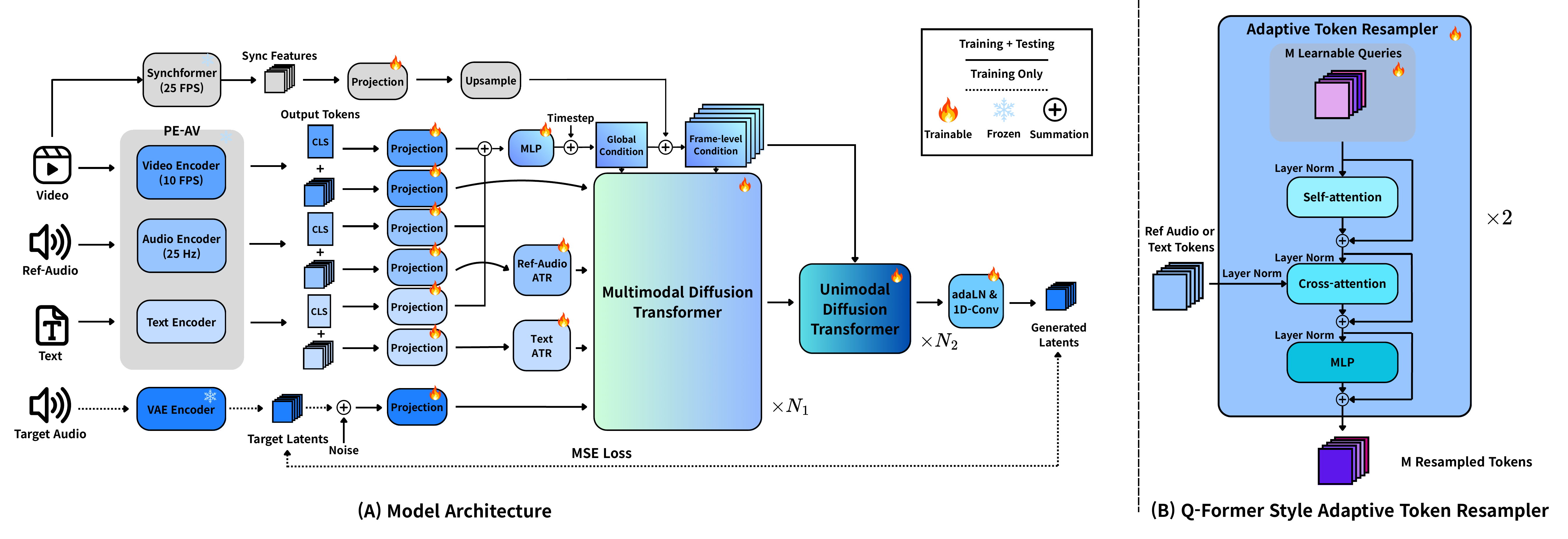}
\caption{(A) Overall architecture of ACMAudio: $PE_{AV}$-encoded conditions enter the joint attention of MMDiT blocks, with the text and reference-audio streams resampled by the ATR. (B) The Adaptive Token Resampler condenses variable-length inputs into $M$ learnable-query tokens.}
\label{fig:architecture}
\end{figure*}

\subsection{PE-AV Encoder}
$PE_{AV}$~\cite{vyas2026pushing} is a family of audio, video, and text encoders jointly trained with scaled contrastive learning over audio--video--caption, audio--caption, and video--caption pairs. The learned [CLS] token of each encoder serves as a precise global representation of its modality.

\section{Method}

ACMAudio generates an audio latent sequence conditioned on a video, a reference audio, and a text prompt. Below we describe the training objective, the architecture with its per-modality conditioning streams unified by the ATR, and the training procedure.

\subsection{Rectified Flow Matching}
\label{sec:fm}
Following prior V2A models~\cite{cheng2025mmaudio, shan2025hunyuanvideo}, we train our network with a conditional flow-matching objective~\cite{lipmanflow} under the rectified-flow formulation~\cite{liu2022flow}. Let $x_1$ denote the VAE latent of the target audio and $x_0 \sim \mathcal{N}(0, I)$ a Gaussian noise sample. Rectified flow defines the intermediate sample as the linear interpolation $x_t = (1 - t)\, x_0 + t\, x_1$ for $t \in [0, 1]$, whose velocity is the constant $x_1 - x_0$. The network $v_\theta$ regresses this velocity given the condition set $C = \{c_\text{vid}, c_\text{ref}, c_\text{txt}\}$:
\begin{equation}
    \mathcal{L}_{\text{CFM}} = \mathbb{E}_{t,\, x_0,\, x_1}
    \left\| v_\theta(x_t, t, C) - (x_1 - x_0) \right\|_2^2,
\label{eq:cfm}
\end{equation}
with $t$ sampled from a logit-normal distribution~\cite{esser2024scaling}. At inference, we solve the corresponding ODE from noise at $t = 0$ to $t = 1$, decode the resulting latents with the pre-trained VAE decoder~\cite{cheng2025mmaudio}, and synthesize the final 44.1\,kHz waveform with a pre-trained vocoder~\cite{lee2022bigvgan}.

\subsection{Architecture}
\label{sec:arch}
As illustrated in Figure~\ref{fig:architecture} (A), our model consists of a stack of $N_1$ MMDiT~\cite{esser2024scaling} blocks followed by $N_2$ unimodal transformer (DiT)~\cite{peebles2023scalable} blocks. The MMDiT blocks perform joint attention over four streams (the noisy audio latents and the video, reference-audio, and text conditions). The condition streams are then discarded, and the subsequent DiT blocks operate on the latent stream alone. The final latent tokens are mapped to the velocity prediction by an output head consisting of an adaptive Layer Normalization (adaLN)~\cite{peebles2023scalable}-modulated 1D convolution. Following prior work~\cite{cheng2025mmaudio, fang2026ac}, we set $N_1{=}7$ and $N_2{=}14$, resulting in a 1.1B-parameter model, comparable in capacity to the baselines. All condition streams are encoded with the corresponding $PE_{AV}$~\cite{vyas2026pushing} encoders, so that all tokens entering the joint attention are drawn from encoders trained for mutual cross-modal alignment.

Within the MMDiT blocks, we apply RoPE~\cite{su2024roformer} only to the latent and video streams, whose frame order carries the timing needed for synchronization. For the same reason, the video stream does not pass through the ATR. The text and reference-audio streams are produced by the ATR, where each learnable query aggregates information independently of sequential order. Positional encoding is therefore unnecessary for these streams, similar to ControlFoley~\cite{yang2026controlfoley}. Likewise, following ControlFoley, we use ConvMLP only for the latent and video streams, which carry temporal structure, and a plain MLP for the text and reference-audio streams.

\paragraph{Video stream.}
The original $PE_{AV}$ video encoder operates at 30\,FPS, and directly adopting this rate would impose an excessive token overhead on the video condition. We therefore extract frames at 10\,FPS, yielding $L_{\text{vid}} = 80$ frame-level features $F_{\text{vid}} \in \mathbb{R}^{L_{\text{vid}} \times h_{\text{vid}}}$ for an 8-second clip. These features are linearly projected and fed into the MMDiT blocks as the video stream.

\paragraph{Reference-audio stream.}
The reference audio is encoded by the $PE_{AV}$ audio encoder at 25\,Hz, producing $F_{\text{ref}} \in \mathbb{R}^{L_{\text{ref}} \times h_{\text{ref}}}$ with $L_{\text{ref}} = 200$ for the 8-second references used in training. The features are linearly projected and then aggregated by the ATR into a fixed set of tokens. Since this mapping is independent of the input length, our model directly accommodates references of unseen lengths, including ones far shorter than those seen in training, and always yields multiple tokens.

\paragraph{Text stream.}
The text prompt is encoded by the $PE_{AV}$ text encoder into $F_{\text{txt}} \in \mathbb{R}^{L_{\text{txt}} \times h_{\text{txt}}}$, and likewise projected and condensed by the ATR into the same fixed-length representation. This is motivated by our caption statistics: valid text tokens average 11.27 (95th pct. 21, max 70), so a fixed-length scheme would spend most of the text budget on padding. The budget saved on padding is instead reallocated to the expanded reference-audio stream for more efficient joint attention.

\paragraph{Global condition.}
Whereas prior models obtain global conditions by mean-pooling or dedicated extractor modules, each $PE_{AV}$ encoder provides a learned [CLS] token that serves as a contrastively aligned global summary of its modality. We therefore use these [CLS] tokens directly: each [CLS] token is linearly projected, their sum is fused by an MLP, and the timestep embedding is added to form the global condition,
\begin{equation}
    c_g = f_g\!\left(\,e'^{\text{CLS}}_{\text{vid}}
    + e'^{\text{CLS}}_{\text{ref}}
    + e'^{\text{CLS}}_{\text{txt}}\,\right) + e_t,
\label{eq:global}
\end{equation}
where $e'^{\text{CLS}}_{\bullet}$ denotes the projected [CLS] token of each modality, $e_t$ is the embedding of the flow-matching timestep $t$, and $f_g$ denotes the MLP fusion module in Figure~\ref{fig:architecture} (A).

\paragraph{Frame-level condition.}
Following MMAudio~\cite{cheng2025mmaudio}, the frame-level condition
is obtained by adding the synchronization features extracted by
Synchformer~\cite{iashin2024synchformer} at 25\,FPS, upsampled to the
temporal resolution of the audio latents, to the global condition.

Both conditions are injected through adaLN, but along different routes. The global condition modulates the condition streams within the MMDiT blocks. The frame-level condition modulates the latent stream and thus accompanies it through both the MMDiT and DiT blocks, providing per-frame temporal guidance throughout the network.

\subsection{Adaptive Token Resampler}
\label{sec:tr}
To unify the variable-length reference-audio and text tokens into fixed, compact streams for the joint attention, we introduce a Q-Former~\cite{li2023blip}-style Adaptive Token Resampler (ATR). As shown in Figure~\ref{fig:architecture} (B), the ATR maintains $M$ learnable queries and refines them through two pre-norm blocks of self-attention, cross-attention to the projected input tokens, and an MLP. The final queries constitute the fixed-length stream fed to the MMDiT blocks.

We set $M = 32$ for both streams, which covers nearly all training captions given the statistics above. We verify on AudioCaps~\cite{kim2019audiocaps} that this compression preserves text controllability: in the text-to-audio setting, our model attains text–audio CLAP similarity within 2–3 points of the full 77-token MMAudio baseline (Appendix~\ref{sec:text-stream}). Adopting the same $M$ for the reference-audio stream expands it far beyond the single token of ControlFoley~\cite{yang2026controlfoley}, while keeping the total condition budget essentially unchanged relative to prior architectures.

Crucially, for the reference stream this aggregation does more than fix the budget: its tokens are views selected by learnable queries rather than projections that preserve the reference's raw temporal order. With retrieved references, our ablations show this improves adherence and synchronization together over linear temporal resampling at the same budget.

\subsection{Training}
\label{sec:training}
We describe the key training choices here; full details of dataset construction, reference retrieval, and optimization are in Appendix~\ref{sec:impl}.

\paragraph{Data.}
Following the standard training corpus of recent V2A models~\cite{cheng2025mmaudio, fang2026ac, yang2026controlfoley}, we train on VGGSound~\cite{chen2020vggsound} together with the audio--text datasets AudioCaps~\cite{kim2019audiocaps}, Clotho~\cite{drossos2020clotho}, and WavCaps~\cite{mei2024wavcaps}. Each audio is divided into 10-second crops, of which only the first 8 seconds serve as the target segment. The remaining 2 seconds are kept unseen during training so that the model cannot exploit trivially contiguous segments. This yields 180k video--audio--text triplets and 1.0M audio--text pairs, from which 2k VGGSound samples are held out for validation.

\paragraph{Reference-audio construction.}

To supply reference-audio conditions at scale, for each target audio we retrieve the most similar 8-second segment using CLAP~\cite{wu2023large} embeddings from the training splits of all four datasets (for validation, from the corresponding held-out splits). Segments from the same source audio or video as the target are excluded to prevent near-duplicates. Targets whose best retrieval falls below a CLAP similarity of 0.77 (approximately the 5th percentile) are trained without the reference condition.

\paragraph{Optimization.}
The model is trained for 300k iterations with a batch size of 512. To enable classifier-free guidance (CFG)~\cite{ho2022classifier}, each modality condition is independently dropped with probability 0.1 and replaced by a learnable null embedding; inherently absent conditions are handled identically.

\section{Experiments}

\subsection{Experimental Setup}

\paragraph{Benchmarks.}
We evaluate our model on the 5k-sample FoleyBench~\cite{dixit2026foleybench} and the 15k-sample VGGSound-test~\cite{chen2020vggsound}. While we report results on both, we adopt FoleyBench as the primary benchmark for our main analysis and ablations. It was explicitly curated to remove samples with mismatched audio--visual alignment and categories unsuitable for Foley evaluation, and, unlike VGGSound-test, it is fully disjoint from the reference retrieval pool described below, enabling a cleaner comparison.

\begin{table*}[!t]
\centering
\small
\setlength{\tabcolsep}{5pt}
\begin{tabular}{llccccccccc}
\toprule
& & \multicolumn{4}{c}{Distribution Matching} & \multicolumn{2}{c}{Audio Quality} & Temporal & \multicolumn{2}{c}{Semantic Alignment} \\
\cmidrule(lr){3-6} \cmidrule(lr){7-8} \cmidrule(lr){9-9} \cmidrule(lr){10-11}
Ref-Audio & Model & FD$_{\text{PANNs}}\downarrow$ & FD$_{\text{PaSST}}\downarrow$ & KL$_{\text{PANNs}}\downarrow$ & KL$_{\text{PaSST}}\downarrow$ & IS$_{\text{PANNs}}\uparrow$ & IS$_{\text{PaSST}}\uparrow$ & DeSync$\downarrow$ & IB$\uparrow$ & PE$_{\text{AV}}\uparrow$ \\
\midrule
\multirow{3}{*}{Searched}
   & AC-Foley     & \textbf{8.37} & 86.69 & 1.77 & 1.55 & 6.51 & 5.54 & 0.6152 & 22.93 & 0.79 \\
 & ControlFoley & 10.05 & 85.97 & 1.67 & 1.32 & 8.99 & 6.84 & 0.5133 & 23.87 & -0.17 \\
 & \textbf{ACMAudio} & 8.79 & \textbf{62.21} & \textbf{1.41} & \textbf{1.05} & \textbf{10.44} & \textbf{8.26} & \textbf{0.5095} & \textbf{29.64} & \textbf{1.87} \\
\midrule
\multirow{3}{*}{GT Last2s}
   & AC-Foley     & 5.65 & 66.49 & \textbf{1.58} & \textbf{1.42} & 6.41 & 5.29 & 0.5852 & 25.24 & 1.59 \\
 & ControlFoley & 8.96 & 112.85 & 1.86 & 1.65 & 8.11 & 6.28 & 0.5603 & 23.34 & 0.06 \\
 & \textbf{ACMAudio} & \textbf{4.10} & \textbf{51.99} & 1.67 & \textbf{1.42} & \textbf{8.79} & \textbf{7.17} & \textbf{0.4867} & \textbf{28.41} & \textbf{2.01} \\
\midrule
\multirow{4}{*}{X}
    & MMAudio     & 10.33 & 91.92 & 2.46 & \textbf{1.91} & \textbf{11.85} & \textbf{9.18} & 0.4208 & \textbf{30.63} & 1.77 \\
 & AC-Foley     & 10.63 & 113.29 & \textbf{2.44} & 2.01 & 10.29 & 8.54 & 0.4915 & 28.39 & 1.21 \\
 & ControlFoley & 13.50 & 131.07 & 2.51 & 2.04 & 11.61 & 9.09 & \textbf{0.4030} & 29.33 & 0.91 \\
 & \textbf{ACMAudio} & \textbf{7.86} & \textbf{73.53} & 2.47 & 1.95 & 9.77 & 7.61 & 0.4728 & 30.51 & \textbf{2.34} \\
\bottomrule
\end{tabular}
\caption{Results on \textit{FoleyBench} across reference-audio conditions.}
\label{tab:comparison_foleybench}
\end{table*}

\begin{table*}[!t]
\centering
\small
\setlength{\tabcolsep}{5pt}
\begin{tabular}{llccccccccc}
\toprule
& & \multicolumn{4}{c}{Distribution Matching} & \multicolumn{2}{c}{Audio Quality} & Temporal & \multicolumn{2}{c}{Semantic Alignment} \\
\cmidrule(lr){3-6} \cmidrule(lr){7-8} \cmidrule(lr){9-9} \cmidrule(lr){10-11}
Ref-Audio & Model & FD$_{\text{PANNs}}\downarrow$ & FD$_{\text{PaSST}}\downarrow$ & KL$_{\text{PANNs}}\downarrow$ & KL$_{\text{PaSST}}\downarrow$ & IS$_{\text{PANNs}}\uparrow$ & IS$_{\text{PaSST}}\uparrow$ & DeSync$\downarrow$ & IB$\uparrow$ & PE$_{\text{AV}}\uparrow$ \\
\midrule
\multirow{3}{*}{Searched}
   & AC-Foley     & 4.38 & 78.18 & 1.05 & 0.88 & 14.92 & 10.39 & 0.5748 & 29.02 & 2.46 \\
 & ControlFoley & \textbf{4.34} & 71.60 & 1.02 & 0.87 & 16.44 & 11.72 & 0.5159 & 28.85 & 1.77 \\
 & \textbf{ACMAudio} & 6.60 & \textbf{70.89} & \textbf{0.80} & \textbf{0.62} & \textbf{19.57} & \textbf{13.60} & \textbf{0.5133} & \textbf{33.44} & \textbf{3.24} \\
\midrule
\multirow{3}{*}{GT Last2s}
   & AC-Foley     & 3.18 & 69.38 & \textbf{1.19} & \textbf{1.04} & 12.79 & 9.13 & 0.5618 & 30.01 & 3.11 \\
 & ControlFoley & 6.74 & 105.02 & 1.62 & 1.54 & 11.99 & 8.99 & 0.5968 & 25.29 & 1.37 \\
 & \textbf{ACMAudio} & \textbf{2.58} & \textbf{62.39} & 1.28 & 1.09 & \textbf{14.69} & \textbf{10.66} & \textbf{0.5132} & \textbf{31.48} & \textbf{3.26} \\
\midrule
\multirow{4}{*}{X}
    & MMAudio     & 6.27 & 89.25 & 1.62 & 1.31 & 20.93 & 14.19 & 0.4478 & 33.53 & 2.97 \\
 & AC-Foley     & 6.47 & 83.98 & 1.71 & 1.39 & 19.10 & 13.46 & 0.4747 & 32.51 & 2.97 \\
 & ControlFoley & 9.20 & 95.42 & 1.78 & 1.45 & \textbf{23.29} & \textbf{16.63} & \textbf{0.4334} & 31.37 & 2.04 \\
 & \textbf{ACMAudio} & \textbf{5.17} & \textbf{72.89} & \textbf{1.56} & \textbf{1.27} & 18.27 & 12.80 & 0.4778 & \textbf{33.86} & \textbf{3.63} \\
\bottomrule
\end{tabular}
\caption{Results on \textit{VGGSound-test} across reference-audio conditions.}
\label{tab:comparison_vggsound}
\end{table*}

\paragraph{Reference-audio scenarios.}
We consider three scenarios that differ in how the reference audio is provided.
(i) \textit{Searched}: the reference is the most similar audio retrieved with CLAP from the test splits of VGGSound, AudioCaps, and Clotho, applying the same similarity threshold and same-source exclusion as in training. Retrieval from the test splits is intentional, as the goal is to supply an acoustically similar reference.
(ii)~\textit{GT Last-2s}: the reference is the non-overlapping last 2 seconds of the ground-truth audio, exactly matching the training and evaluation protocol of AC-Foley~\cite{fang2026ac}. Clips shorter than 8 seconds are filtered out. (iii)~\textit{No reference}: no reference audio is provided, measuring pure V2A performance.
Within each scenario all models share the same sample set. The common-subset results show the same trends (Appendix~\ref{sec:common-subset}). In all scenarios, the text prompt is provided alongside, following prior work. We use a CFG strength of 4.5 and 25 sampling steps, identical to the default settings of the baselines.

\paragraph{Baselines.}
We compare against AC-Foley~\cite{fang2026ac} and ControlFoley~\cite{yang2026controlfoley}, the reference-conditioned V2A models with public code and checkpoints, in the reference-given scenarios. For the no-reference scenario, we additionally include MMAudio~\cite{cheng2025mmaudio} (large-v2) as a strong V2A-only baseline. All baselines are run with their official code and released checkpoints.

\paragraph{Metrics.}
Following prior work, we measure distribution matching with the Fr\'echet Distance (FD) and Kullback--Leibler (KL) distance, and audio quality with the Inception Score (IS)~\cite{salimans2016improved}. Each is computed with both PaSST~\cite{koutini2022efficient}, which operates on 32\,kHz audio, and PANNs~\cite{kong2020panns}, which operates on 16\,kHz audio. Temporal alignment between video and audio is measured by the DeSync estimated with Synchformer~\cite{iashin2024synchformer}, averaging the predictions over the first and last 4.8-second windows of the 8-second generation. Semantic alignment between video and audio is measured by the ImageBind score (IB)~\cite{girdhar2023imagebind}. We additionally introduce a $PE_{AV}$ score, computed as the embedding similarity between the audio [CLS] token and the video [CLS] token extracted by the respective $PE_{AV}$ encoders. Since our model directly consumes $PE_{AV}$ features, however, we report this score for informational purposes only. Finally, for the \textit{Searched} scenario, we quantify reference adherence as the similarity between the reference and the generated audio with both LAION-CLAP~\cite{wu2023large} (L-CLAP) and MS-CLAP~\cite{elizalde2023clap}. All metrics are computed with the \texttt{av-benchmark} toolkit~\cite{cheng2025mmaudio}. 

\subsection{Main Results}

\paragraph{Searched-reference scenario.}
As shown in Tables~\ref{tab:comparison_foleybench} and~\ref{tab:comparison_vggsound}, ACMAudio achieves the best performance on both benchmarks on every metric reported in these tables except FD$_{\text{PANNs}}$. Even under the same PANNs backbone our model attains the best KL, and it clearly leads on FD$_{\text{PaSST}}$ (32\,kHz), whereas PANNs operates on 16\,kHz. Table~\ref{tab:clap} further shows that ACMAudio attains the highest L-CLAP similarity on both benchmarks. ControlFoley directly consumes the reference's CLAP embedding, yet ACMAudio still leads on L-CLAP. ACMAudio also surpasses AC-Foley, which uses neither CLAP model, on both measures, so the adherence gain is unlikely to be a metric artifact. The largest gap is in semantic alignment, where our IB of 29.64 exceeds the baselines by over 5.7 points (23.87 / 22.93). Unlike the $PE_{AV}$ score, IB uses an encoder that none of the models consume. This shows that ACMAudio follows the reference without losing audio--visual semantics, whereas both baselines lose much of it once a reference is injected.

\begin{table}[t]
\centering
\small
\setlength{\tabcolsep}{2pt}
\begin{tabular}{lcccc}
\toprule
& \multicolumn{2}{c}{FoleyBench} & \multicolumn{2}{c}{VGGSound} \\
\cmidrule(lr){2-3} \cmidrule(lr){4-5}
Model & L-CLAP $\uparrow$ & MS-CLAP $\uparrow$ & L-CLAP $\uparrow$ & MS-CLAP $\uparrow$ \\
\midrule
AC-Foley     & 65.59 & 68.01 & 74.94 & 73.85 \\
ControlFoley & 71.39 & \textbf{73.30} & 77.20 & \textbf{78.53} \\
\textbf{ACMAudio}         & \textbf{73.90} & 70.97 & \textbf{80.94} & 76.16 \\
\bottomrule
\end{tabular}
\caption{CLAP similarity scores across benchmarks.}
\label{tab:clap}
\end{table}

\begin{figure}[t]
\centering
\includegraphics[width=0.9\columnwidth]{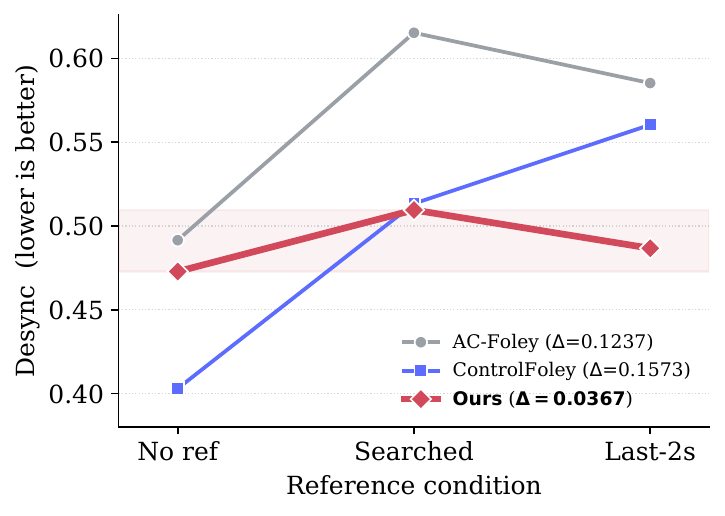}
\caption{Synchronization stability under reference injection.}
\label{fig:desync_stability}
\end{figure}

\paragraph{GT Last-2s scenario.}
This scenario exactly matches AC-Foley's training configuration. Despite being trained solely with searched references, ACMAudio surpasses AC-Foley on most metrics on both benchmarks (KL being the main exception) and also records the best DeSync. Notably, although ACMAudio never saw 2-second references during training, its DeSync in this scenario (0.4867) is even better than under \textit{Searched} (0.5095).  The length-invariant ATR handles the unseen 2-second length without adaptation. In addition, a reference from the same recording shares the target's temporal character, which steers generation toward the correct sound events instead of away from the video.

\paragraph{No-reference scenario.}
When no reference is given, ACMAudio trails the best baselines on DeSync (0.4728 vs.\ 0.4030 on FoleyBench) and IS by clear margins. We attribute this to the training-time counterpart of the token-budget trade-off in our ablations. A model trained to exploit a 32-token reference stream learns to rely on it, so it loses more when that stream is replaced by the null embedding than baselines that allocate the reference at most a single token. Indeed, no-reference DeSync recovers monotonically as the training-time budget shrinks ($M{=}32{\to}0$: $0.4728{\to}0.4467$; Appendix~\ref{sec:full-ablation}). Nevertheless, ACMAudio achieves the best FD on both benchmarks---including MMAudio, a dedicated V2A model---and remains best or on par on semantic alignment. This indicates that even without a reference it generates diverse, contextually appropriate audio.

\paragraph{Cross-scenario analysis.}
AC-Foley performs best in its own training configuration (\textit{GT Last-2s}), but synchronizes poorly in all reference-given settings (DeSync above 0.55) and shows the weakest adherence. ControlFoley is robust in the retrieval setting and best synchronized without a reference, but degrades sharply under \textit{GT Last-2s}. Only ACMAudio combines strong reference adherence with stable synchronization across reference conditions (DeSync range 0.0367 vs.\ 0.1237--0.1573; Figure~\ref{fig:desync_stability}). It also has the lowest DeSync in both reference-given scenarios, clearly under \textit{GT Last-2s} and narrowly under \textit{Searched}.

\subsection{Human Study}

\begin{table}[t]
\centering
\small
\setlength{\tabcolsep}{1pt}
\begin{tabular}{llcccc}
\toprule
Setting & Model & Qual & Sync & Sim & Overall \\
\midrule
\multirow{4}{*}{Intra.}
 & AC-Foley     & 3.40 {\small$\pm$.11} & 3.33 {\small$\pm$.13} & \textbf{3.32} {\small$\pm$.12} & 3.35 {\small$\pm$.07} \\
 & ControlFoley & 3.32 {\small$\pm$.12} & 3.28 {\small$\pm$.13} & 3.14 {\small$\pm$.12} & 3.25 {\small$\pm$.07} \\
 & \textbf{ACMAudio} & \textbf{3.53} {\small$\pm$.11} & \textbf{3.71} {\small$\pm$.12} & 3.25 {\small$\pm$.12} & \textbf{3.50} {\small$\pm$.07} \\
 \cmidrule(lr){2-6}
 & \textit{Friedman $p$} & \textit{0.006} & \textit{$<$0.001} & \textit{0.016} & \textit{$<$0.001} \\
\midrule
\multirow{4}{*}{Inter.}
 & AC-Foley     & 3.09 {\small$\pm$.11} & 3.19 {\small$\pm$.12} & 2.85 {\small$\pm$.14} & 3.04 {\small$\pm$.07} \\
 & ControlFoley & 3.20 {\small$\pm$.11} & 3.03 {\small$\pm$.13} & 3.45 {\small$\pm$.12} & 3.23 {\small$\pm$.07} \\
 & \textbf{ACMAudio} & \textbf{3.50} {\small$\pm$.12} & \textbf{3.52} {\small$\pm$.12} & \textbf{3.61} {\small$\pm$.12} & \textbf{3.54} {\small$\pm$.07} \\
 \cmidrule(lr){2-6}
 & \textit{Friedman $p$} & \textit{$<$0.001} & \textit{$<$0.001} & \textit{$<$0.001} & \textit{$<$0.001} \\
\midrule
\multirow{4}{*}{Total}
 & AC-Foley     & 3.25 {\small$\pm$.08} & 3.26 {\small$\pm$.09} & 3.09 {\small$\pm$.09} & 3.20 {\small$\pm$.05} \\
 & ControlFoley & 3.26 {\small$\pm$.08} & 3.15 {\small$\pm$.10} & 3.30 {\small$\pm$.09} & 3.24 {\small$\pm$.05} \\
 & \textbf{ACMAudio} & \textbf{3.52} {\small$\pm$.09} & \textbf{3.62} {\small$\pm$.09} & \textbf{3.43} {\small$\pm$.09} & \textbf{3.52} {\small$\pm$.05} \\
 \cmidrule(lr){2-6}
 & \textit{Friedman $p$} & \textit{$<$0.001} & \textit{$<$0.001} & \textit{$<$0.001} & \textit{$<$0.001} \\
\bottomrule
\end{tabular}
\caption{Human evaluation results. Scores are MOS (1--5, higher is better) with 95\% CI half-widths ($\pm$).}
\label{tab:human_qual}
\end{table}

\begin{table*}[t]
\centering
\small
\setlength{\tabcolsep}{4.5pt}
\begin{tabular}{ccccccccccc}
\toprule
$M$ & Ref.\ Enc. & Vid./Txt.\ Enc. & ATR & FD$_\text{PaSST}\downarrow$ & KL$_\text{PaSST}\downarrow$ & IS$_\text{PaSST}\uparrow$ & DeSync$\downarrow$ & IB$\uparrow$ & L-CLAP$\uparrow$ & MS-CLAP$\uparrow$ \\
\midrule
0~(cond.\ only) & $PE_{AV}$ & $PE_{AV}$ & --         & 62.35 & 1.13 & 8.46 & \textbf{0.4720} & \textbf{31.13} & 70.41 & 67.38 \\
1               & $PE_{AV}$ & $PE_{AV}$ & \checkmark & 59.81 & 1.08 & 8.27 & 0.4906 & 30.75 & 73.21 & 70.34 \\
8               & $PE_{AV}$ & $PE_{AV}$ & \checkmark & \textbf{59.48} & 1.07 & 8.27 & 0.4947 & 30.41 & 73.28 & 70.24 \\
\midrule
32 & BEATs     & $PE_{AV}$ & \checkmark & 61.28 & 1.11 & 8.44 & 0.5004 & 30.03 & 72.75 & 69.52 \\
32 & $PE_{AV}$ & CLIP      & \checkmark & 65.07 & 1.07 & \textbf{8.67} & 0.5010 & 30.18 & 73.23 & 70.11 \\
32 & $PE_{AV}$ & $PE_{AV}$ & $\times$   & 61.10 & 1.11 & 8.44 & 0.5194 & 30.44 & 71.97 & 68.59 \\
\midrule
32 & $PE_{AV}$ & $PE_{AV}$ & \checkmark & 62.21 & \textbf{1.05} & 8.26 & 0.5095 & 29.64 & \textbf{73.90} & \textbf{70.97} \\
\bottomrule
\end{tabular}
\caption{Ablation on the conditioning design: reference token budget ($M$), conditioning encoders, and the ATR.}
\label{tab:ablation_design}
\end{table*}

To assess practical utility, we conduct a human study designed around real-world use cases. We consider two settings. In \textit{Intraclass}, the video and the reference audio come from different fine-grained categories within the same class (e.g., dubbing a Chihuahua video with a Doberman bark). In \textit{Interclass}, they come from related but distinct classes (e.g., dubbing a cat video with a lion roar). After quality filtering (Appendix~\ref{sec:human-protocol}), we select 16 video--reference pairs for each setting. Given these pairs, samples are generated without text prompts, so that any reference resemblance is attributable to the reference audio alone rather than to overlapping textual cues. All generated samples used in the study are available on our project page.

Participants rated each sample on a 5-point MOS scale along three axes: audio quality (Qual), temporal synchronization (Sync), and reference similarity (Sim). For every axis in each setting, we test whether the three models differ with a Friedman test and report its $p$-value in Table~\ref{tab:human_qual}. All comparisons reach significance ($p<0.05$), and most fall below $0.001$.
Overall, ACMAudio attains the best aggregate score on all three axes and the best overall score in both settings. Its clearest lead is on synchronization, the axis most affected by RID. Even in \textit{Intraclass}, where overlapping confidence intervals leave the Qual and Sim rankings unclear, its Sync (3.71) lies outside the baselines' intervals. In the harder \textit{Interclass} setting, ACMAudio ranks first on all three axes. Its Qual, Sync, and Overall intervals do not overlap with those of the baselines, and the same holds for \textit{Total}.
Reference similarity is the one axis with a mixed picture. Judged by mean alone, ACMAudio trails AC-Foley in \textit{Intraclass} (3.25 vs.\ 3.32), although their intervals overlap. In this setting, the reference is already acoustically close to the video's natural sound. In \textit{Interclass} and in aggregate, however, ACMAudio's Sim rises above AC-Foley's confidence interval while remaining within overlapping range of ControlFoley (3.43 vs.\ 3.30 in \textit{Total}). Its similarity is thus clearly higher than AC-Foley's and comparable to ControlFoley's.

\begin{figure}[t]
\centering
\includegraphics[width=0.85\columnwidth]{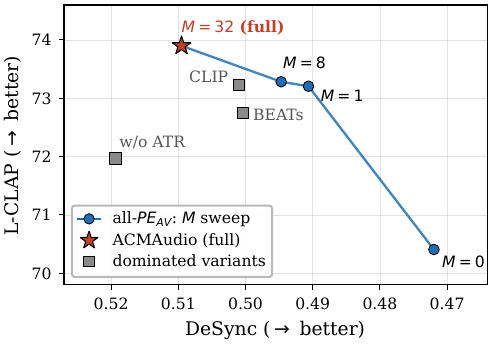}
\caption{Adherence--synchronization trade-off.}
\label{fig:pareto}
\end{figure}

\subsection{Ablation Study}
We ablate the three components of our conditioning design---the reference token budget $M$, the conditioning encoders, and the ATR---on FoleyBench under the \textit{Searched} scenario (Table~\ref{tab:ablation_design}; Appendix~\ref{sec:full-ablation}). We read the results along the two axes that define RID: reference adherence and audio--visual synchronization.

\paragraph{Token budget.}
Enlarging the reference stream from a condition-only injection ($M{=}0$) to 32 tokens traces a consistent trade-off (Figure~\ref{fig:pareto}): adherence rises monotonically (L-CLAP 70.41${\to}$73.90) while DeSync and IB degrade (0.4720${\to}$0.5095; 31.13${\to}$29.64). The more reference information enters the joint attention, the more it competes with the video signal, so we treat $M$ as a choice of operating point. We set $M{=}32$ because adherence is the defining objective of AC-V2A. Even at this largest budget, our DeSync (0.5095) remains clearly below AC-Foley's and on par with ControlFoley's under \textit{Searched} (0.6152 / 0.5133; Table~\ref{tab:comparison_foleybench}). The chosen budget also matches the 32-token text stream, keeping the total condition budget comparable to the baselines (144 vs.\ 141--142 tokens; Table~\ref{tab:budget}).

\paragraph{Conditioning encoders.}
We next ask whether the trade-off hinges on cross-modal alignment or merely on encoder capability. Keeping everything else identical ($M{=}32$, ATR), we break the alignment from opposite sides. One variant swaps the reference encoder for BEATs~\cite{chen2023beats}, which is pre-trained without cross-modal alignment. The other keeps $PE_{AV}$ on the reference path and swaps the video and text encoders for CLIP~\cite{radford2021learning}. The latter leaves the reference pathway untouched yet still loses adherence (73.23 vs.\ 73.90 L-CLAP). This suggests that the gap comes from whether the reference tokens share an embedding space with the tokens they compete with in the joint attention, not from reference-encoder capability. Both variants also shift DeSync by nearly the same amount (0.5004 and 0.5010 vs.\ 0.5095), moving along the trade-off without improving on it. Moreover, $PE_{AV}$ reaches superior points on \emph{both} axes at a quarter of the budget. At $M{=}8$ (73.28, 0.4947), it strictly dominates both variants, supporting the tri-modally aligned encoders as the conditioning backbone.

\paragraph{Adaptive Token Resampler.}
Finally, we replace the ATR with linear temporal resampling of the projected reference tokens down to the same $M{=}32$, preserving the token budget but retaining the reference's raw temporal ordering. Under \textit{Searched}, this variant is strictly dominated by the full model: both L-CLAP (71.97 vs.\ 73.90) and DeSync (0.5194 vs.\ 0.5095) degrade. Unlike the token budget, the ATR is therefore not a point on the trade-off but a Pareto improvement. Its learnable queries select what to extract from the reference, giving the model a richer view of the reference's acoustic identity without the temporal structure that competes with the video's synchronization signal. This competition arises because a retrieved reference carries its own timing, unrelated to the video. Under \textit{GT Last-2s}, the reference instead comes from the same recording and shares the target's timing, so the order kept by linear resampling becomes helpful, and the linear variant attains better DeSync (0.4678 vs.\ 0.4867; Appendix~\ref{sec:full-ablation}). The ATR thus favors the typical AC-V2A case, in which the reference's timing is unrelated to the video.

\section{Conclusion}
We presented ACMAudio, an audio-conditioned video-to-audio model that conditions on the tri-modally aligned $PE_{AV}$ encoders and reallocates the joint-attention budget from padded text toward an expanded reference stream aggregated by the ATR. We further identified Reference-Induced Desynchronization and characterized it as a trade-off between reference adherence and synchronization, against which we validated every design choice. Our configurations trace a Pareto frontier on this plane, and ACMAudio adopts its most adherence-oriented point. This point still matches or exceeds every reference-conditioned baseline in synchronization, varies little across reference conditions, and attains the best results on most metrics in reference-given scenarios. A human study further confirms its practical effectiveness.
\paragraph{Limitations.}
RID is mitigated but not eliminated. Injecting a reference still incurs a nonzero synchronization cost relative to the no-reference setting, and our design shapes this trade-off favorably rather than removing it. We discuss this residual cost, failure cases on acoustically distant references, and future directions in Appendix~\ref{sec:limitations}.

\section*{Acknowledgments}
This work was supported by the Institute of Information \& Communications Technology Planning \& Evaluation (IITP) grant funded by the Korea government (MSIT) (No. RS-2025-25441313, Professional AI Talent Development Program for Multimodal AI Agents, 50\%), by the Korea Planning \& Evaluation Institute of Industrial Technology (KEIT) grant funded by the Korea government (MOTIR) (No. RS-2026-25625718, Development and Demonstration of a Lightweight Manufacturing Foundation Model Specialized for Complex Assembly Processes, 40\%), and by the Institute of Information \& Communications Technology Planning \& Evaluation (IITP) under the Artificial Intelligence Innovation Human Resources Development (IITP-RS-2026-25547954) grant funded by the Korea government (MSIT) (10\%).

\bibliography{aaai2027}

\appendix
\setcounter{secnumdepth}{2}
\renewcommand{\thesection}{\Alph{section}}
\renewcommand{\thesubsection}{\thesection.\arabic{subsection}}

\section{Implementation Details}
\label{sec:impl}
\begin{table}[t]
\centering
\small
\begin{tabular}{lc}
\toprule
Component & Value \\
\midrule
MMDiT blocks ($N_1$) & 7 \\
DiT blocks ($N_2$) & 14 \\
Total parameters & 1.1B \\
Hidden dimension & 896 \\
Attention heads & 14 \\
$PE_{AV}$ encoder variant & large (frozen) \\
$PE_{AV}$ video / text feature dim & 1024 \\
$PE_{AV}$ ref-audio feature dim & 1792 \\
Global ([CLS]) embedding dim & 1024 \\
Video frame resolution & $336\times336$ \\
Audio sample rate & 44.1\,kHz \\
VAE latent rate / channels & 43.07\,Hz / 40 \\
Vocoder & BigVGAN (frozen) \\
Latent stream length (8\,s) & ${\sim}345$ \\
Video stream ($L_{\text{vid}}$, 10\,FPS, 8\,s) & 80 \\
Ref-audio encoder rate & 25\,Hz ($L_{\text{ref}}{=}200$ @ 8\,s) \\
ATR queries ($M$, text / ref-audio) & 32 / 32 \\
ATR blocks & 2 (pre-norm) \\
ATR hidden dim / heads & 896 / 14 \\
\bottomrule
\end{tabular}
\caption{Model hyperparameters.}
\label{tab:hparams-model}
\end{table}
\subsection{Model and Training Details}
\label{sec:impl-model}

\paragraph{Architecture hyperparameters.}
Our model consists of $N_1{=}7$ MMDiT blocks followed by $N_2{=}14$ unimodal DiT blocks with a hidden dimension of 896 and 14 attention heads, totaling 1.1B parameters, comparable in capacity to the baselines. All condition streams are encoded with the \emph{large} variant of the $PE_{AV}$ encoder family \citep{vyas2026pushing}, kept frozen throughout: video frames are extracted at 10\,FPS and preprocessed with the default $PE_{AV}$ transform (each frame resized to $336\times336$) before being encoded into per-frame embeddings, the reference audio is encoded by the $PE_{AV}$ audio encoder, and the text prompt by its text encoder. The 1024-dimensional $PE_{AV}$ video and text tokens, the 1792-dimensional $PE_{AV}$ reference-audio tokens, the 1024-dimensional [CLS] embeddings of each modality, and the 40-dimensional VAE latents are all linearly projected to the 896-dimensional model width before entering the network. All condition features are pre-computed offline; no encoder is updated during training. For the audio latent space, we adopt the pre-trained VAE released by MMAudio \citep{cheng2025mmaudio}, which encodes 44.1\,kHz audio into 40-dimensional latents at 43.07\,Hz, yielding a latent stream of ${\sim}345$ tokens for an 8-second clip. Waveforms are synthesized from the decoded representation with the pre-trained BigVGAN~\cite{lee2022bigvgan} vocoder, likewise following MMAudio; both the VAE and the vocoder are kept frozen. Table~\ref{tab:hparams-model} summarizes the full configuration.

\begin{table}[t]
\centering
\small
\begin{tabular}{lc}
\toprule
Setting & Value \\
\midrule
Iterations & 300k \\
Global batch size & 512 \\
Optimizer & AdamW ($\beta{=}(0.9, 0.95)$) \\
Peak learning rate & $1.0\times10^{-4}$ \\
Warmup & linear, 1k steps \\
LR schedule & step, $\times0.1$ @ \{180k, 240k\} \\
Weight decay & $1.0\times10^{-4}$ \\
Gradient clipping & 1.0 \\
Condition dropout & 0.1 (video+sync joint; ref, text indep.) \\
$t$ sampling & logit-normal, $(\mu, \sigma){=}(0, 1)$ \\
Hardware / wall-clock & 8$\times$ NVIDIA H100, ${\sim}$48\,h \\
Precision & bfloat16 \\
\bottomrule
\end{tabular}
\caption{Training hyperparameters.}
\label{tab:hparams-train}
\end{table}

\paragraph{Optimization.}
The model is trained for 300k iterations with a global batch size of 512 on 8 NVIDIA H100 GPUs for approximately 48 hours, using AdamW ($\beta{=}(0.9, 0.95)$, weight decay $10^{-4}$) with a peak learning rate of $10^{-4}$, a linear warmup over the first 1k steps, and step decay by a factor of 0.1 at 180k and 240k iterations. Gradients are clipped to a norm of 1.0, and training runs in bfloat16 mixed precision. The flow-matching timestep $t$ is sampled from a logit-normal distribution with $(\mu, \sigma) = (0, 1)$, i.e., a standard normal passed through the sigmoid. Table~\ref{tab:hparams-train} summarizes these settings.

To enable classifier-free guidance, conditions are stochastically dropped during training and replaced by learnable null embeddings (maintained separately for each sequence stream and each global [CLS] condition): the video and synchronization features are dropped jointly as a single video condition with probability 0.1, while the reference-audio and text conditions are each dropped by independent draws with probability 0.1. Inherently absent conditions (e.g., audio--text pairs without video, or targets without a valid retrieved reference) are replaced by the same null embeddings.

\begin{table}[t]
\centering
\small
\begin{tabular}{lcccc}
\toprule
Model & Video & Text & Ref-audio & Total \\
\midrule
MMAudio & 64 & 77 & -- & 141 \\
AC-Foley & 64 & 77 & 0 & 141 \\
ControlFoley & 64 & 77 & 1 & 142 \\
ACMAudio & 80 & 32 & 32 & 144 \\
\bottomrule
\end{tabular}
\caption{Condition token budget entering the joint attention. AC-Foley injects the reference only outside the joint attention (denoted 0); MMAudio accepts no reference.}
\label{tab:budget}
\end{table}

\paragraph{Post-hoc EMA.}
For model stabilization, we employ post-hoc exponential moving averaging (EMA) \citep{karras2024analyzing}, synthesizing the EMA profile after training with a consistent relative width $\sigma_{\text{rel}} = 0.05$ across all models, including every ablation variant.

\paragraph{Classifier-free guidance.}
At inference we apply a single guidance scale jointly over all conditions, with strength 4.5 and 25 sampling steps, identical to the default settings of the baselines; the exact formulation is given in Appendix~\ref{sec:cfg}.

\paragraph{Token budget breakdown.}
Table~\ref{tab:budget} details the condition token budget entering the joint attention. The baselines inherit the MMAudio configuration of 64 video tokens (8\,FPS over 8 seconds) and a fixed 77-token text stream, to which ControlFoley adds a single CLAP reference token, yielding 141--142 tokens; these counts follow the official implementations of each baseline. ACMAudio spends 80 video tokens (10\,FPS), 32 text tokens, and 32 reference-audio tokens, for a total of 144. The total budget is therefore essentially matched, and our gains stem from redistributing budget away from padded text toward the reference audio rather than from added attention capacity.

\paragraph{On the video frame rate.}
ACMAudio uses 10 FPS video features (80 tokens) versus the baselines' 8 FPS (64 tokens), raising the question of whether the higher temporal resolution itself contributes to the synchronization results. Three observations argue against this. First, in all MMAudio-derived models, including both the baselines and ours, temporal guidance is dominated by the shared Synchformer features injected at 25 FPS through the frame-level condition, identical across all models; the video stream primarily carries semantic content. Second, the evidence for our RID attributions is FPS-invariant: the cross-condition stability (Figure~\ref{fig:desync_stability}; Appendix~\ref{sec:common-subset}) and the ablations (Table~\ref{tab:abl-full}, extending Table~\ref{tab:ablation_design}) are within-model comparisons conducted at a fixed 10 FPS, and within them DeSync varies substantially (0.4720--0.5095) with the reference budget alone, which indicates that synchronization is governed by the reference pathway rather than by video resolution. Third, a resolution advantage would apply uniformly across scenarios, yet ACMAudio trails ControlFoley on DeSync when no reference is given (0.4728 vs.\ 0.4030) and leads only under reference injection, which is the opposite of what a video-resolution account would predict. We chose 10 FPS as the natural integer subsampling of the 30 FPS $PE_{AV}$ encoder; 8 FPS would require non-uniform frame sampling.

\paragraph{BEATs ablation variant.}
For the reference-encoder ablation (Table~\ref{tab:ablation_design}), we replace only the $PE_{AV}$ reference-audio encoder with BEATs~\citep{chen2023beats} (iter3+, frozen), which produces 768-dimensional features at approximately 49\,Hz, yielding $L_{\text{ref}}{=}392$ tokens for an 8-second reference. As with the $PE_{AV}$ features, the BEATs outputs are linearly projected to the 896-dimensional model width by a projection layer trained from scratch, and aggregated by the ATR into the same $M{=}32$ tokens; the ATR is length-invariant, so the nearly twofold difference in input token count ($392$ vs.\ $200$) requires no further adaptation. Since BEATs provides no [CLS]-style global embedding aligned with the other modalities, the global reference condition is obtained by mean-pooling the encoder output tokens. The architecture, data, reference retrieval, optimization, and EMA protocol remain identical to the full model.

\paragraph{CLIP ablation variant.}
For the video/text-encoder ablation (Table~\ref{tab:ablation_design}), we keep the reference pathway intact, with the reference audio still encoded by the $PE_{AV}$ audio encoder and aggregated by the ATR into $M{=}32$ tokens, and replace only the $PE_{AV}$ video and text encoders with CLIP~\citep{radford2021learning}, the same encoder adopted by MMAudio~\citep{cheng2025mmaudio} and inherited by all baselines. Frames are preprocessed with CLIP's default transform and extracted at the same 10\,FPS as the full model, so the video stream retains $L_{\text{vid}}{=}80$ tokens; the text prompt is likewise encoded by the CLIP text encoder and condensed by the ATR into $M{=}32$ tokens. The condition token budget entering the joint attention is therefore identical to the full model (Table~\ref{tab:budget}), and the CLIP features are linearly projected to the 896-dimensional model width by projection layers trained from scratch. As in the BEATs variant, the global video and text conditions are obtained by mean-pooling the respective encoder output tokens, and following the standard practice of prior CLIP-based V2A backbones, these pooled features replace the corresponding [CLS] tokens in Eq.~\eqref{eq:global}, while the global reference condition still comes from the $PE_{AV}$ audio [CLS] token. The architecture, data, reference retrieval, optimization, and EMA protocol remain identical to the full model. This variant thus isolates cross-modal alignment from encoder capability, since the only change is whether the video and text tokens share an embedding space with the reference tokens in the joint attention.

\begin{table}[t]
\centering
\small
\setlength{\tabcolsep}{1pt}
\begin{tabular}{lcccc}
\toprule
Module & MMAudio & ControlFoley & AC-Foley & ACMAudio \\
\midrule
Generative network      & 1{,}031 & 2{,}823 & 1{,}084 & 1{,}174 \\
\midrule
\multicolumn{5}{l}{\textit{Conditioning encoders}} \\
CLIP                    & 987     & 987     & 987     & --      \\
$PE_{AV}$ (large)       & --      & --      & --      & 2{,}309 \\
CAV-MAE-ST              & --      & 191     & --      & --      \\
CLAP                    & --      & 200     & --      & --      \\
MusicGen-Style          & --      & 1{,}673 & --      & --      \\
VAE encoder             & --      & --      & 129     & --      \\
\midrule
\multicolumn{5}{l}{\textit{Shared audio back-end}} \\
Synchformer             & 122     & 122     & 122     & 122     \\
VAE decoder             & 176     & 176     & 176     & 176     \\
BigVGAN                 & 122     & 122     & 122     & 122     \\
\midrule
Total                   & 2{,}438 & 6{,}294 & 2{,}621 & 3{,}904 \\
\bottomrule
\end{tabular}
\caption{Inference-stack parameters (millions), measured from the
official checkpoints and inference configurations. Counts are computed directly.}
\label{tab:params}
\end{table}

\paragraph{Inference-stack parameter breakdown.}
Table~\ref{tab:params} details the full inference stack of each model, measured by instantiating every module loaded by the official inference scripts and counting parameters directly; main-network counts are cross-checked against the released checkpoint state dicts. ControlFoley does not report parameter totals, but our measurement is consistent with its stated 18+36-block backbone. All models share the same audio back-end (Synchformer, VAE decoder, BigVGAN). ACMAudio's generative network (1.17B) matches MMAudio (1.03B) and AC-Foley (1.08B), and is well under half of ControlFoley's 2.82B. While the $PE_{AV}$ encoder is the largest single conditioning module (2.31B), it replaces both CLIP and the separate reference-audio encoders used by the baselines, so the total stack (3.90B) amounts to 62\% of ControlFoley's 6.29B. The parameters dedicated to reference processing also differ considerably: AC-Foley adds a 129M VAE encoder and ControlFoley adds 1.87B (CLAP + MusicGen-Style) solely for the reference pathway, whereas ACMAudio requires no dedicated reference module, since the reference stream is encoded by the audio encoder of the same $PE_{AV}$ model. All conditioning encoders are frozen in every model compared here, and in our pipeline their features are precomputed and cached, so the encoder stack contributes neither to training cost nor to repeated-generation latency (Appendix~\ref{sec:inference-cost}).

\subsection{Dataset Construction}
\label{sec:impl-data}

We train on VGGSound together with the audio--text datasets AudioCaps, Clotho, and WavCaps, following the standard corpus of recent V2A models.

\paragraph{Overlap filtering.}
Following MMAudio \citep{cheng2025mmaudio}, we remove cross-dataset overlaps between training and evaluation data: samples in the AudioCaps and WavCaps training splits that overlap with the VGGSound test set are removed, and conversely, VGGSound training samples that overlap with the AudioCaps test set are removed.

\paragraph{Cropping protocol.}
Every remaining audio is divided into 10-second crops, and only the first 8 seconds of each crop serve as the target segment (and, likewise, as the retrieval segment in Appendix~\ref{sec:impl-retrieval}); the remaining 2 seconds are kept unseen during training. This serves two purposes: it prevents the model from exploiting trivially contiguous segments, and it ensures that the \textit{GT Last-2s} protocol is evaluated on held-out audio. To avoid over-representing long recordings and to maximize sample diversity, at most 7 crops are taken from each source audio. Audios shorter than 10 seconds contribute a single crop consisting of their first 8 seconds, and audios shorter than 8 seconds are excluded.

After filtering and cropping, this yields 180k video--audio--text triplets from VGGSound and 1.0M audio--text pairs from AudioCaps, Clotho, and WavCaps, both counted in crop units; the reference-audio condition for each sample is constructed separately by retrieval (Appendix~\ref{sec:impl-retrieval}). During training, the VGGSound triplets are oversampled by a factor of 3 relative to the audio--text data.

\paragraph{Validation split.}
2k VGGSound samples are randomly held out for validation.

\subsection{Reference Retrieval}
\label{sec:impl-retrieval}

For each target audio we retrieve the most similar (top-1) 8-second segment using LAION-CLAP embeddings (checkpoint \texttt{music\_speech\_audioset\_epoch\_15\_esc\_89.98}) from the training splits of all four datasets; for validation samples, retrieval is performed over the corresponding held-out splits so that no training audio can serve as a validation reference. The retrieval index is built from the same 8-second segments used as training targets (the first 8 seconds of each 10-second crop; Appendix~\ref{sec:impl-data}), totaling 1.2M segments. Those originating from the same source audio or the same source video as the target are excluded to prevent near-duplicates. Targets whose best retrieval falls below a CLAP similarity of 0.77, chosen near the 5th percentile of best-match similarities (exact 5th percentile: 0.7781; 96.05\% of targets retain a reference; see Appendix~\ref{sec:retrieval-stats}) are trained without the reference condition, i.e., with the null embedding.

\begin{table}[t]
\centering
\small
\begin{tabular}{lc}
\toprule
Statistic & Value \\
\midrule
Mean / Median & 0.8864 / 0.8929 \\
Std.\ dev. & 0.0600 \\
Min / Max & 0.3569 / 1.0000 \\
1\% / 5\% / 10\% pct. & 0.7293 / 0.7781 / 0.8042 \\
25\% / 75\% pct. & 0.8477 / 0.9316 \\
95\% / 99\% pct. & 0.9730 / 0.9953 \\
\midrule
Ratio $\geq$ 0.77 (threshold) & 96.05\% \\
\bottomrule
\end{tabular}
\caption{Statistics of best-match CLAP similarities between training targets and retrieved references.}
\label{tab:retrieval-stats}
\end{table}

\subsection{Baseline Evaluation Protocol}
\label{sec:baseline-protocol}
AC-Foley is trained to consume a 2-second reference; in the \textit{Searched} scenario we therefore provide it with the first 2 seconds of the retrieved 8-second reference, and in \textit{GT Last-2s} with the held-out segment as-is, matching its training configuration. ControlFoley conditions on a single CLAP embedding, which is length-invariant, so the full reference is used in both scenarios. ACMAudio consumes the full reference in both scenarios without any length adaptation, as described in the main text.

\section{Inference Cost}
\label{sec:inference-cost}
On a single H100 GPU with batch size 1, generating an 8-second clip takes 6.2\,s on average (25 sampling steps; measured over 100 runs after warmup), with a peak GPU memory footprint of 20.4\,GB. The cost is dominated by condition preparation: extracting the frozen $PE_{AV}$ and synchronization features from the input video and reference audio accounts for 3.9\,s (63\%; this stage also includes video decoding, whose variability across clips explains most of the run-to-run variance), whereas the generative network itself requires only 2.2\,s for the full 25-step sampling and 0.1\,s for VAE decoding and vocoding. Since the condition features are computed once per input, repeated generations for the same video--reference pair, which are common when exploring seeds or prompts in a Foley workflow, reuse the cached features and incur only the ${\sim}2.3$\,s generation cost, so the large frozen encoder stack (Table~\ref{tab:params}) does not slow down interactive use.

\section{Classifier-Free Guidance Formulation}
\label{sec:cfg}

At inference, we solve the rectified-flow ODE from $t{=}0$ to $t{=}1$ with a single guidance scale applied jointly over all conditions:
\begin{equation}
\tilde{v}_\theta(x_t, t, C) = v_\theta(x_t, t, \varnothing) + s\,\big( v_\theta(x_t, t, C) - v_\theta(x_t, t, \varnothing) \big),
\label{eq:cfg}
\end{equation}
where $C=\{c_{\text{vid}}, c_{\text{ref}}, c_{\text{txt}}\}$ is the full condition set, $\varnothing$ denotes the learnable null embeddings for all modalities simultaneously, and $s{=}4.5$. When a condition is absent at inference (e.g., no text prompt), its null embedding is used in both terms, so guidance is effectively applied only over the provided conditions.

\begin{table*}[t]
\centering
\small
\setlength{\tabcolsep}{5pt}
\begin{tabular}{lcccccccc}
\toprule
Model & FD$_{\text{PANNs}}\downarrow$ & FD$_{\text{PaSST}}\downarrow$ & KL$_{\text{PANNs}}\downarrow$ & KL$_{\text{PaSST}}\downarrow$ & IS$_{\text{PANNs}}\uparrow$ & IS$_{\text{PaSST}}\uparrow$ & L-CLAP$_{\text{text}}\uparrow$ & MS-CLAP$_{\text{text}}\uparrow$ \\
\midrule
MMAudio      & \underline{20.79} & \underline{186.89} & \textbf{1.46} & \textbf{1.31} & \underline{13.86} & 11.18 & \textbf{36.88} & \textbf{45.00} \\
AC-Foley     & 25.35 & 191.44 & 1.62 & \underline{1.39} & \textbf{14.47} & \textbf{11.77} & \underline{36.21} & 40.56 \\
ControlFoley & 27.49 & 227.65 & 1.98 & 1.92 & 12.28 & \underline{11.21} & 24.98 & 39.69 \\
ACMAudio         & \textbf{16.97} & \textbf{134.90} & \underline{1.59} & 1.41 & 13.45 & 10.81 & 34.67 & \underline{41.70} \\
\bottomrule
\end{tabular}
\caption{Text-to-audio results on AudioCaps. L-CLAP$_{\text{text}}$ and MS-CLAP$_{\text{text}}$ denote the text--audio CLAP similarity between the input caption and the generated audio.}
\label{tab:t2a}
\end{table*}
\section{Analysis of the Compressed Text Stream}
\label{sec:text-stream}

\begin{figure}[t]
\centering
\includegraphics[width=0.95\columnwidth]{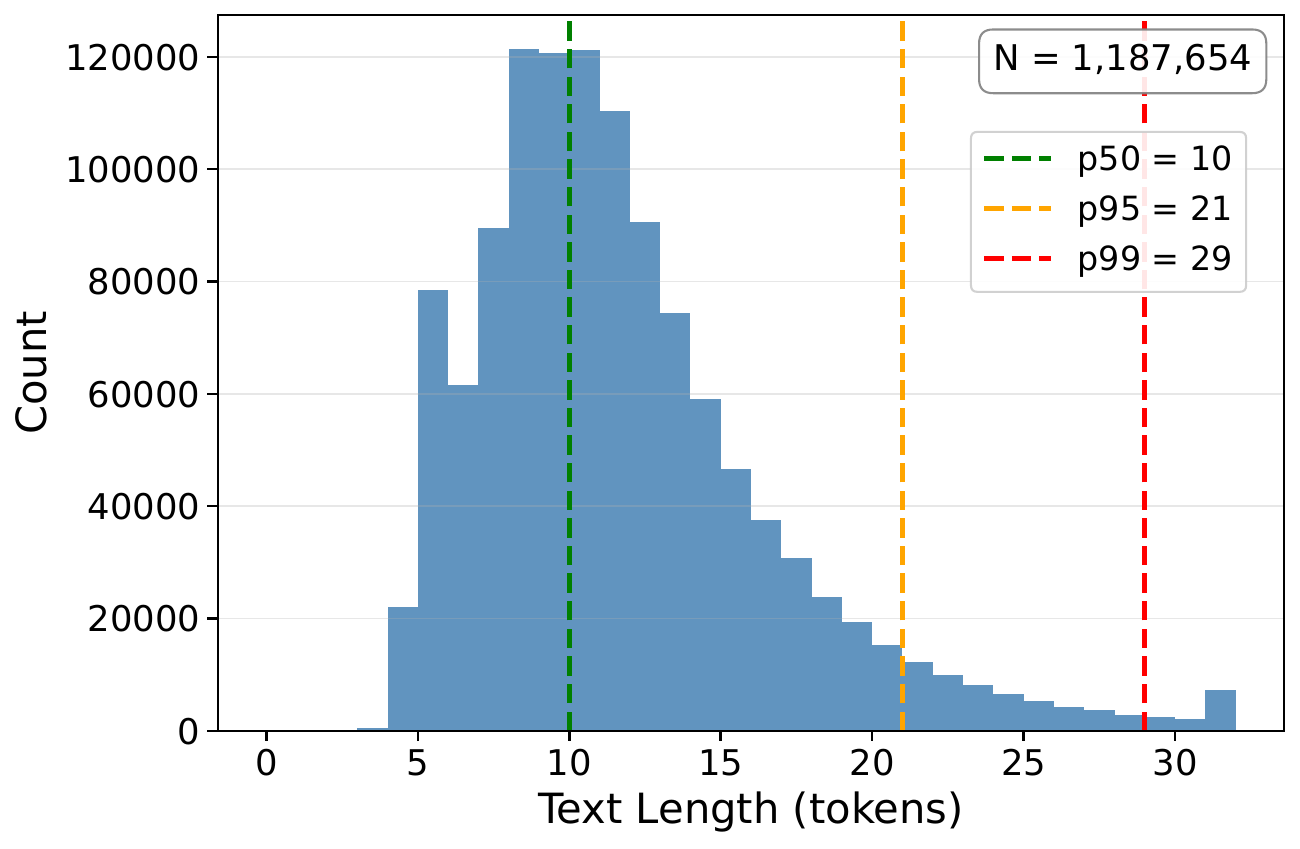}
\caption{Distribution of valid text-token counts over training captions. Dashed lines mark the median (10), 95th percentile (21), and 99th percentile (29); the horizontal axis is truncated at 30 tokens for display (maximum 70).}
\label{fig:caption-hist}
\end{figure}

\paragraph{Caption token statistics.}
Figure~\ref{fig:caption-hist} shows the distribution of valid text-token counts over our training captions, as encoded by the $PE_{AV}$ text tokenizer. The number of valid tokens averages 11.27 (median 10), with a 95th percentile of 21, a 99th percentile of 29, and a maximum of 70. Under a fixed 77-token scheme, the vast majority of the text budget would therefore be spent on padding; our $M{=}32$ ATR budget exceeds the 99th percentile of this distribution, and the remaining budget is reallocated to the expanded reference-audio stream.

\paragraph{Text-to-audio validation on AudioCaps.}
The statistics above indicate that 32 tokens are sufficient in principle; we next verify empirically that the compression preserves text controllability. We evaluate all models in the text-to-audio setting on AudioCaps, providing only the text prompt (no video, no reference). As shown in Table~\ref{tab:t2a}, ACMAudio attains a text--audio L-CLAP similarity within 2.2 points and an MS-CLAP similarity within 3.3 points of the full 77-token MMAudio baseline, while achieving the best distribution matching (FD) on both backbones. This indicates that condensing the text stream from 77 to 32 tokens through the ATR causes only a small loss in text controllability, while the freed budget benefits the reference stream as shown in the main text.

\section{Reference Retrieval Statistics}
\label{sec:retrieval-stats}

\begin{figure}[t]
\centering
\includegraphics[width=0.95\columnwidth]{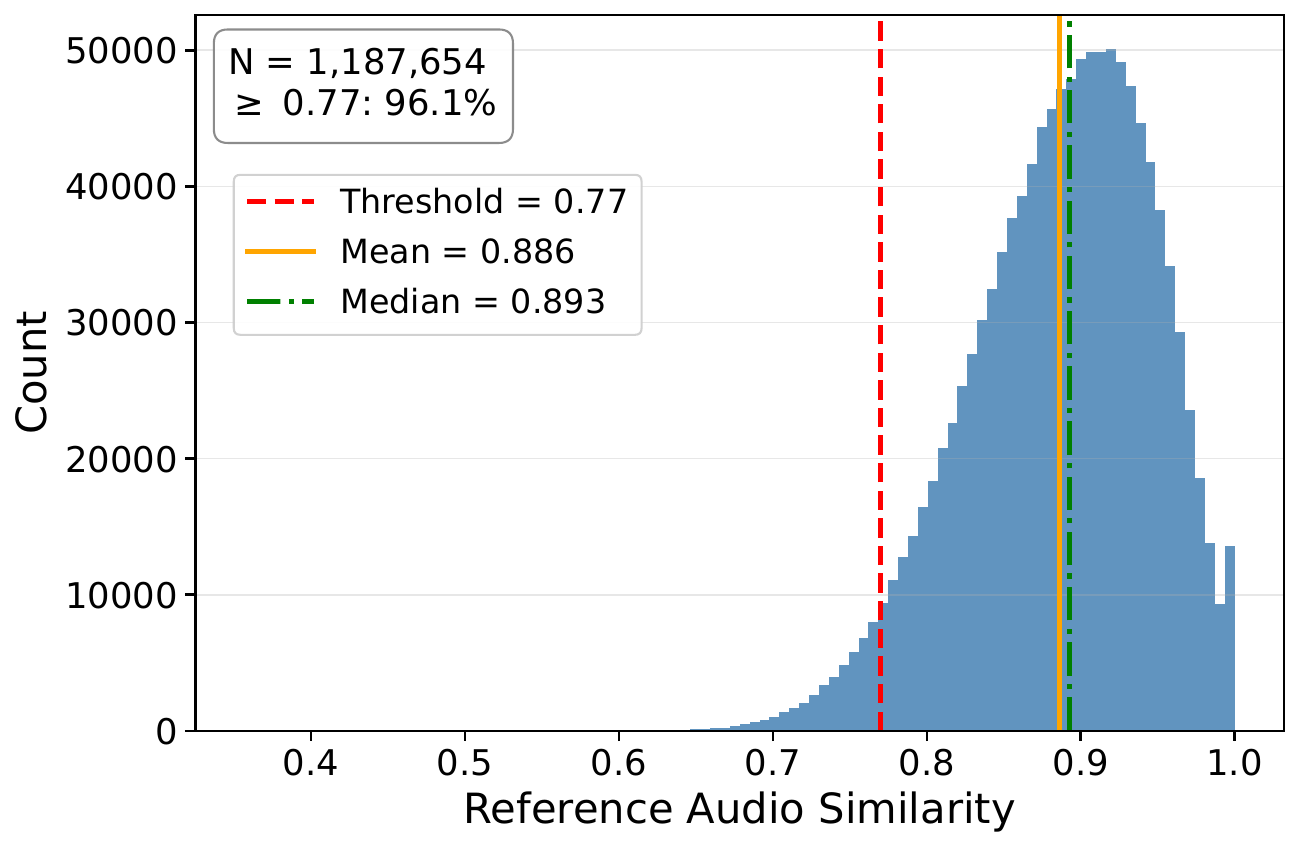}
\caption{Distribution of best-match CLAP similarities in the training set. The red dashed line marks the 0.77 (5th percentile) threshold below which no reference is provided; solid and dash-dotted lines mark the mean (0.8864) and median (0.8929).}
\label{fig:clap-hist}
\end{figure}

Figure~\ref{fig:clap-hist} shows the distribution of best-match CLAP similarities between each training target and its retrieved reference, and Table~\ref{tab:retrieval-stats} summarizes its statistics over all 1{,}187{,}654 training targets. The 0.77 threshold approximately corresponds to the 5th percentile of this distribution; targets below it are trained without a reference. In total, 96.05\% of training samples are paired with a retrieved reference.

\paragraph{Evaluation-time retrieval statistics.}
For the \textit{Searched} scenario, the retrieved references exhibit a best-match CLAP similarity of $0.8495 \pm 0.0500$ (mean $\pm$ std) on VGGSound-test and $0.8273 \pm 0.0413$ on FoleyBench. Both are slightly lower than the training-time distribution (mean 0.8864; Table~\ref{tab:retrieval-stats}), which is expected since evaluation retrieval draws from the much smaller test-split pools; the FoleyBench mean is lower still, consistent with it being fully disjoint from the retrieval pool. Since ACMAudio achieves its reference-adherence gains under this slightly harder retrieval condition, its results do not rely on unusually close references.

Throughout, retrieval similarities (this appendix and Appendix~\ref{sec:impl-retrieval}) are reported as raw cosine similarities in $[0,1]$, whereas the reference-adherence scores in the result tables (L-CLAP, MS-CLAP) follow the common convention of scaling by 100.

\begin{table*}[t]
\centering
\small
\setlength{\tabcolsep}{5pt}
\begin{tabular}{llccccccccc}
\toprule
& & \multicolumn{4}{c}{Distribution Matching} & \multicolumn{2}{c}{Audio Quality} & Temporal & \multicolumn{2}{c}{Semantic Alignment} \\
\cmidrule(lr){3-6} \cmidrule(lr){7-8} \cmidrule(lr){9-9} \cmidrule(lr){10-11}
Ref-Audio & Model & FD$_{\text{PANNs}}\downarrow$ & FD$_{\text{PaSST}}\downarrow$ & KL$_{\text{PANNs}}\downarrow$ & KL$_{\text{PaSST}}\downarrow$ & IS$_{\text{PANNs}}\uparrow$ & IS$_{\text{PaSST}}\uparrow$ & DeSync$\downarrow$ & IB$\uparrow$ & PE$_{\text{AV}}\uparrow$ \\
\midrule
\multirow{3}{*}{Searched}
 & AC-Foley     & 8.26 & 88.65 & 1.76 & 1.55 & 6.38 & 5.43 & 0.6178 & 22.95 & 0.77 \\
 & ControlFoley & 8.95 & 87.28 & 1.65 & 1.32 & 8.85 & 6.73 & 0.5182 & 23.98 & -0.18 \\
 & \textbf{ACMAudio} & \textbf{6.86} & \textbf{64.11} & \textbf{1.39} & \textbf{1.06} & \textbf{10.11} & \textbf{8.09} & \textbf{0.5104} & \textbf{29.70} & \textbf{1.88} \\
\midrule
\multirow{3}{*}{GT Last2s}
 & AC-Foley     & 6.71 & 76.43 & \textbf{1.35} & 1.23 & 6.53 & 5.53 & 0.5965 & 26.84 & 1.84 \\
 & ControlFoley & 10.27 & 123.94 & 1.66 & 1.49 & 8.22 & 6.43 & 0.5705 & 24.89 & 0.43 \\
 & \textbf{ACMAudio} & \textbf{5.01} & \textbf{63.81} & 1.42 & \textbf{1.21} & \textbf{8.85} & \textbf{7.45} & \textbf{0.5017} & \textbf{29.82} & \textbf{2.28} \\
\midrule
\multirow{4}{*}{X}
 & MMAudio      & 10.84 & 105.05 & \textbf{2.15} & \textbf{1.68} & \textbf{11.42} & \textbf{8.97} & 0.4456 & \textbf{31.87} & 2.01 \\
 & AC-Foley     & 12.27 & 128.71 & 2.18 & 1.79 & 10.09 & 8.42 & 0.5229 & 29.54 & 1.42 \\
 & ControlFoley & 13.75 & 137.60 & 2.19 & 1.79 & 11.08 & 8.79 & \textbf{0.4357} & 30.54 & 1.12 \\
 & \textbf{ACMAudio} & \textbf{9.28} & \textbf{93.74} & 2.20 & 1.77 & 9.57 & 7.62 & 0.4951 & 31.80 & \textbf{2.54} \\
\bottomrule
\end{tabular}
\caption{Results on the \textit{FoleyBench} common subset (2{,}448 samples) across reference-audio conditions.}
\label{tab:common-foley}
\end{table*}

\begin{table*}[t]
\centering
\small
\setlength{\tabcolsep}{5pt}
\begin{tabular}{llccccccccc}
\toprule
& & \multicolumn{4}{c}{Distribution Matching} & \multicolumn{2}{c}{Audio Quality} & Temporal & \multicolumn{2}{c}{Semantic Alignment} \\
\cmidrule(lr){3-6} \cmidrule(lr){7-8} \cmidrule(lr){9-9} \cmidrule(lr){10-11}
Ref-Audio & Model & FD$_{\text{PANNs}}\downarrow$ & FD$_{\text{PaSST}}\downarrow$ & KL$_{\text{PANNs}}\downarrow$ & KL$_{\text{PaSST}}\downarrow$ & IS$_{\text{PANNs}}\uparrow$ & IS$_{\text{PaSST}}\uparrow$ & DeSync$\downarrow$ & IB$\uparrow$ & PE$_{\text{AV}}\uparrow$ \\
\midrule
\multirow{3}{*}{Searched}
 & AC-Foley     & 3.64 & 78.17 & 1.05 & 0.88 & 14.89 & 10.36 & 0.5748 & 29.02 & 2.46 \\
 & ControlFoley & \textbf{3.50} & 71.60 & 1.02 & 0.87 & 16.41 & 11.70 & 0.5159 & 28.85 & 1.77 \\
 & \textbf{ACMAudio} & 4.23 & \textbf{70.89} & \textbf{0.80} & \textbf{0.62} & \textbf{19.53} & \textbf{13.57} & \textbf{0.5133} & \textbf{33.45} & \textbf{3.24} \\
\midrule
\multirow{3}{*}{GT Last2s}
 & AC-Foley     & 3.67 & 74.17 & \textbf{1.03} & \textbf{0.90} & 14.08 & 9.95 & 0.5651 & 31.15 & 3.31 \\
 & ControlFoley & 7.58 & 107.67 & 1.48 & 1.42 & 12.89 & 9.63 & 0.5962 & 26.53 & 1.64 \\
 & \textbf{ACMAudio} & \textbf{2.80} & \textbf{65.60} & 1.11 & 0.95 & \textbf{16.00} & \textbf{11.52} & \textbf{0.5182} & \textbf{32.59} & \textbf{3.47} \\
\midrule
\multirow{4}{*}{X}
 & MMAudio      & 5.72 & 93.92 & 1.36 & 1.12 & 21.63 & 14.67 & 0.4525 & 34.48 & 3.15 \\
 & AC-Foley     & 6.11 & 88.23 & 1.48 & 1.20 & 20.19 & 14.08 & 0.4816 & 33.48 & 2.89 \\
 & ControlFoley & 8.45 & 97.32 & 1.52 & 1.23 & \textbf{23.91} & \textbf{16.99} & \textbf{0.4419} & 32.37 & 2.23 \\
 & \textbf{ACMAudio} & \textbf{4.97} & \textbf{76.81} & \textbf{1.34} & \textbf{1.09} & 19.39 & 13.46 & 0.4843 & \textbf{34.86} & \textbf{3.78} \\
\bottomrule
\end{tabular}
\caption{Results on the \textit{VGGSound-test} common subset (10{,}974 samples) across reference-audio conditions.}
\label{tab:common-vgg}
\end{table*}

\begin{table}[t]
\centering
\small
\setlength{\tabcolsep}{2pt}
\begin{tabular}{lcccc}
\toprule
& \multicolumn{2}{c}{FoleyBench} & \multicolumn{2}{c}{VGGSound} \\
\cmidrule(lr){2-3} \cmidrule(lr){4-5}
Model & L-CLAP $\uparrow$ & MS-CLAP $\uparrow$ & L-CLAP $\uparrow$ & MS-CLAP $\uparrow$ \\
\midrule
AC-Foley     & 65.67 & 68.19 & 74.94 & 73.85 \\
ControlFoley & 71.46 & \textbf{73.43} & 77.19 & \textbf{78.53} \\
\textbf{ACMAudio} & \textbf{73.80} & 70.80 & \textbf{80.94} & 76.16 \\
\bottomrule
\end{tabular}
\caption{Reference adherence on the common subsets (\textit{Searched}).}
\label{tab:common-clap}
\end{table}

\section{Results on the Common Subset}
\label{sec:common-subset}

Because the three reference scenarios filter samples differently (e.g., \textit{GT Last-2s} removes clips shorter than 8 seconds, and \textit{Searched} removes targets without a valid retrieval), the main results (Tables~\ref{tab:comparison_foleybench} and~\ref{tab:comparison_vggsound}) evaluate each scenario on its own sample set. Here we re-evaluate all models and scenarios on the intersection of the three sample sets: 2{,}448 of the 5k FoleyBench samples (Table~\ref{tab:common-foley}) and 10{,}974 of the 15k VGGSound-test samples (Table~\ref{tab:common-vgg}), with reference adherence reported in Table~\ref{tab:common-clap}. The trends of the main results are unchanged on both benchmarks: ACMAudio remains the strongest on semantic alignment in the reference-given scenarios and, on reference adherence, leads on L-CLAP while remaining close on MS-CLAP, and its DeSync stays within a narrow range across conditions; the baselines likewise reproduce their respective failure profiles (AC-Foley's poor synchronization in all reference-given settings, ControlFoley's sharp degradation under \textit{GT Last-2s}). The synchronization-stability comparison of Figure~\ref{fig:desync_stability}, which is computed over scenario-specific sample sets, also holds on identical samples: on the common subsets, ACMAudio's DeSync range across reference conditions is 0.0153 on FoleyBench and 0.0339 on VGGSound-test, versus 0.0949--0.1348 and 0.0932--0.1543 for the baselines.

\begin{table*}[t]
\centering
\small
\setlength{\tabcolsep}{0.5pt}
\begin{tabular}{ccccccccccccccc}
\toprule
$M$ & Ref. Enc. & Vid./Txt. Enc. & ATR & FD$_{\text{PANNs}}\downarrow$ & FD$_{\text{PaSST}}\downarrow$ & KL$_{\text{PANNs}}\downarrow$ & KL$_{\text{PaSST}}\downarrow$ & DeSync$\downarrow$ & IS$_{\text{PANNs}}\uparrow$ & IS$_{\text{PaSST}}\uparrow$ & IB$\uparrow$ & PE$_{\text{AV}}\uparrow$ & L-CLAP$\uparrow$ & MS-CLAP$\uparrow$ \\
\midrule
0 & $PE_{AV}$ & $PE_{AV}$ & --   & 8.14 & 62.35 & 1.48 & 1.13 & \textbf{0.4720} & 10.51 & 8.46 & \textbf{31.13} & \textbf{2.58} & 70.41 & 67.38 \\
1 & $PE_{AV}$ & $PE_{AV}$ & \checkmark & 7.73 & 59.81 & 1.43 & 1.08 & 0.4906 & 10.15 & 8.27 & 30.75 & 2.18 & 73.21 & 70.34 \\
8 & $PE_{AV}$ & $PE_{AV}$ & \checkmark & 8.18 & \textbf{59.48} & 1.42 & 1.07 & 0.4947 & 10.22 & 8.27 & 30.41 & 2.07 & 73.28 & 70.24 \\
\midrule
32 & BEATs     & $PE_{AV}$ & \checkmark & \textbf{6.80} & 61.28 & 1.46 & 1.11 & 0.5004 & 10.41 & 8.44 & 30.03 & 1.94 & 72.75 & 69.52 \\
32 & $PE_{AV}$ & CLIP      & \checkmark & 7.41 & 65.07 & 1.47 & 1.07 & 0.5010 & \textbf{10.86} & \textbf{8.67} & 30.18 & 1.54 & 73.23 & 70.11 \\
32 & $PE_{AV}$ & $PE_{AV}$ & $\times$   & 7.81 & 61.10 & 1.47 & 1.11 & 0.5194 & 10.42 & 8.44 & 30.44 & 2.09 & 71.97 & 68.59 \\
\midrule
32 & $PE_{AV}$ & $PE_{AV}$ & \checkmark & 8.79 & 62.21 & \textbf{1.41} & \textbf{1.05} & 0.5095 & 10.44 & 8.26 & 29.64 & 1.87 & \textbf{73.90} & \textbf{70.97} \\
\bottomrule
\end{tabular}
\caption{Full ablation of the token budget $M$, the conditioning encoders, and the Adaptive Token Resampler (ATR) on FoleyBench under the \textit{Searched} scenario, extending Table~\ref{tab:ablation_design} with the complete metric suite. \textit{ATR}~=~$\times$ denotes the linear-resampling variant that interpolates the projected reference tokens along time down to the same $M{=}32$ budget, matching the token budget while retaining temporal ordering.}
\label{tab:abl-full}
\end{table*}

\begin{table*}[t]
\centering
\small
\setlength{\tabcolsep}{4pt}
\begin{tabular}{cccccccccc}
\toprule
$M$ & FD$_{\text{PANNs}}\downarrow$ & FD$_{\text{PaSST}}\downarrow$ & KL$_{\text{PANNs}}\downarrow$ & KL$_{\text{PaSST}}\downarrow$ & DeSync$\downarrow$ & IS$_{\text{PANNs}}\uparrow$ & IS$_{\text{PaSST}}\uparrow$ & IB$\uparrow$ & PE$_{\text{AV}}\uparrow$ \\
\midrule
0 (cond.\ only) & 8.55 & 69.68 & 2.43 & 1.91 & \textbf{0.4467} & \textbf{10.38} & 8.01 & \textbf{32.30} & \textbf{3.13} \\
1               & 8.02 & 70.97 & 2.43 & 1.90 & 0.4563 & 9.94  & 7.66 & 31.88 & 2.74 \\
8               & \textbf{7.70} & \textbf{67.77} & \textbf{2.41} & \textbf{1.89} & 0.4644 & 10.26 & \textbf{8.16} & 31.37 & 2.68 \\
32 (full)       & 7.86 & 73.53 & 2.47 & 1.95 & 0.4728 & 9.77  & 7.61 & 30.51 & 2.34 \\
\bottomrule
\end{tabular}
\caption{Full ablation of our model over the reference token budget $M$ under the \textit{No-reference} scenario (FoleyBench), complementing Table~\ref{tab:ablation_design} with the complete metric suite.}
\label{tab:abl-budget-noref-full}
\end{table*}

\section{Full Ablation Results}
\label{sec:full-ablation}

Table~\ref{tab:abl-full} extends the ablations of Table~\ref{tab:ablation_design} with the full metric suite, including the PANNs-based metrics.

Table~\ref{tab:abl-budget-noref-full} additionally reports the full metric suite for the reference token-budget sweep under the \textit{No-reference} scenario, referenced in the no-reference-scenario discussion of the main results. Even though no reference audio is provided in this scenario (the reference stream is entirely replaced by the null embedding), a larger training-time reference budget $M$ still affects the results at inference. DeSync degrades monotonically as $M$ grows from 0 to 32 (0.4467$\to$0.4728), and the two video-grounded semantic metrics decrease accordingly: IB falls from 32.30 to 30.51 and $PE_{\text{AV}}$ from 3.13 to 2.34. This is consistent with our account in the main text of the training-time counterpart of RID: a model trained with a wider reference stream relies more on it, so replacing that stream with the null embedding at test time degrades performance more, and the degradation grows with the share of the joint attention allocated to the reference during training. In contrast, the distribution-matching and audio-quality metrics (FD, KL, IS) do not show a consistent trend across $M$ (e.g., FD$_{\text{PANNs}}$ drops to 7.70 at $M{=}8$ and rises again to 7.86 at $M{=}32$). This indicates that, when the reference is nulled, a larger reference budget mainly affects the video-related temporal and semantic metrics rather than overall audio fidelity.

\paragraph{ATR under GT Last-2s.}
The Pareto improvement of the ATR in Table~\ref{tab:ablation_design} is measured under \textit{Searched}, where the reference's timing is unrelated to the video. Under \textit{GT Last-2s}, the reference comes from the same recording and shares the target's temporal character, and the linear-resampling variant attains better DeSync than the full model (0.4678 vs.\ 0.4867). In this case, the temporal order preserved by linear resampling matches the video's timing instead of competing with it. The ATR gives up this case-specific gain for robustness in the typical AC-V2A use case, where the reference's timing is unrelated to the video.

\section{Results with REPA}
\label{sec:repa}

We additionally investigate applying REPA \citep{yurepresentation} to our model. The intermediate latent features at the third unimodal DiT block are projected by a dedicated head and aligned with the $PE_{AV}$ audio [CLS] embedding of the ground-truth target audio, and the resulting alignment loss is added to the flow-matching objective with weight $\lambda{=}0.5$:
\begin{equation}
\mathcal{L} = \mathcal{L}_{\text{CFM}} + \lambda\,\mathcal{L}_{\text{REPA}}.
\label{eq:repa}
\end{equation}
Tables~\ref{tab:repa-foley} and \ref{tab:repa-vgg} report the full results on FoleyBench and VGGSound-test across all three reference scenarios, and Table~\ref{tab:repa-clap} reports reference adherence under the \textit{Searched} scenario.

REPA strengthens distribution matching in most settings and semantic alignment throughout: on FoleyBench it improves FD$_{\text{PANNs}}$ under \textit{Searched} and \textit{No-reference} (e.g., 8.79$\rightarrow$6.64 under \textit{Searched}), with similar gains on VGGSound-test (e.g., 6.60$\rightarrow$3.79), the exceptions being \textit{GT Last-2s}, where FD$_{\text{PANNs}}$ slightly worsens on both benchmarks (4.10$\rightarrow$4.32; 2.58$\rightarrow$2.66), and FD$_{\text{PaSST}}$, which improves only without a reference; KL improves in nearly every setting on both benchmarks. The $PE_{AV}$ gain is expected by construction, because the REPA objective directly aligns intermediate features with the $PE_{AV}$ audio embedding. IB, by contrast, is computed with an independent encoder that is used by neither the model nor the alignment loss, so its consistent improvement (e.g., 29.64$\rightarrow$31.55 on FoleyBench \textit{Searched}) indicates an actual improvement in audio--visual semantic alignment. However, these gains come with three costs. First, synchronization degrades: DeSync worsens in all four reference-given settings (e.g., 0.5095$\rightarrow$0.5184 on FoleyBench \textit{Searched}; 0.5132$\rightarrow$0.5500 on VGGSound \textit{GT Last-2s}). Second, audio quality drops, with IS decreasing across the board. Third, reference adherence declines: as shown in Table~\ref{tab:repa-clap}, both L-CLAP and MS-CLAP fall on both benchmarks. Since reference adherence and stable synchronization are the central objectives of this work, we do not adopt REPA in our main model, and report these results for completeness.

\begin{table*}[t]
\centering
\small
\setlength{\tabcolsep}{4pt}
\begin{tabular}{llccccccccc}
\toprule
& & \multicolumn{4}{c}{Distribution Matching} & \multicolumn{2}{c}{Audio Quality} & Temporal & \multicolumn{2}{c}{Semantic Alignment} \\
\cmidrule(lr){3-6} \cmidrule(lr){7-8} \cmidrule(lr){9-9} \cmidrule(lr){10-11}
Ref-Audio & Model & FD$_{\text{PANNs}}\downarrow$ & FD$_{\text{PaSST}}\downarrow$ & KL$_{\text{PANNs}}\downarrow$ & KL$_{\text{PaSST}}\downarrow$ & IS$_{\text{PANNs}}\uparrow$ & IS$_{\text{PaSST}}\uparrow$ & DeSync$\downarrow$ & IB$\uparrow$ & PE$_{\text{AV}}\uparrow$ \\
\midrule
\multirow{2}{*}{Searched}
 & ACMAudio & 8.79 & \textbf{62.21} & 1.41 & 1.05 & \textbf{10.44} & \textbf{8.26} & \textbf{0.5095} & 29.64 & 1.87 \\
 & \textit{\hspace{0.5em}+ REPA} & \textbf{6.64} & 64.01 & \textbf{1.38} & \textbf{1.04} & 9.35 & 7.65 & 0.5184 & \textbf{31.55} & \textbf{3.05} \\
\midrule
\multirow{2}{*}{GT Last2s}
 & ACMAudio & \textbf{4.10} & \textbf{51.99} & \textbf{1.67} & 1.42 & \textbf{8.79} & \textbf{7.17} & \textbf{0.4867} & 28.41 & 2.01 \\
 & \textit{\hspace{0.5em}+ REPA} & 4.32 & 53.57 & 1.68 & \textbf{1.36} & 8.18 & 6.67 & 0.5057 & \textbf{30.62} & \textbf{3.17} \\
\midrule
\multirow{2}{*}{X}
 & ACMAudio & 7.86 & 73.53 & 2.47 & 1.95 & \textbf{9.77} & \textbf{7.61} & 0.4728 & 30.51 & 2.34 \\
 & \textit{\hspace{0.5em}+ REPA} & \textbf{7.33} & \textbf{71.17} & \textbf{2.40} & \textbf{1.94} & 8.96 & 7.26 & \textbf{0.4648} & \textbf{32.49} & \textbf{3.35} \\
\bottomrule
\end{tabular}
\caption{Effect of REPA on \textit{FoleyBench} across reference-audio conditions.}
\label{tab:repa-foley}
\end{table*}

\begin{table*}[t]
\centering
\small
\setlength{\tabcolsep}{4pt}
\begin{tabular}{llccccccccc}
\toprule
& & \multicolumn{4}{c}{Distribution Matching} & \multicolumn{2}{c}{Audio Quality} & Temporal & \multicolumn{2}{c}{Semantic Alignment} \\
\cmidrule(lr){3-6} \cmidrule(lr){7-8} \cmidrule(lr){9-9} \cmidrule(lr){10-11}
Ref-Audio & Model & FD$_{\text{PANNs}}\downarrow$ & FD$_{\text{PaSST}}\downarrow$ & KL$_{\text{PANNs}}\downarrow$ & KL$_{\text{PaSST}}\downarrow$ & IS$_{\text{PANNs}}\uparrow$ & IS$_{\text{PaSST}}\uparrow$ & DeSync$\downarrow$ & IB$\uparrow$ & PE$_{\text{AV}}\uparrow$ \\
\midrule
\multirow{2}{*}{Searched}
 & ACMAudio & 6.60 & \textbf{70.89} & 0.80 & 0.62 & \textbf{19.57} & \textbf{13.60} & \textbf{0.5133} & 33.44 & 3.24 \\
 & \textit{\hspace{0.5em}+ REPA} & \textbf{3.79} & 71.41 & \textbf{0.78} & \textbf{0.61} & 17.97 & 12.52 & 0.5422 & \textbf{34.79} & \textbf{4.08} \\
\midrule
\multirow{2}{*}{GT Last2s}
 & ACMAudio & \textbf{2.58} & \textbf{62.39} & 1.28 & 1.09 & \textbf{14.69} & \textbf{10.66} & \textbf{0.5132} & 31.48 & 3.26 \\
 & \textit{\hspace{0.5em}+ REPA} & 2.66 & 65.09 & \textbf{1.22} & \textbf{1.03} & 13.97 & 10.19 & 0.5500 & \textbf{33.20} & \textbf{4.17} \\
\midrule
\multirow{2}{*}{X}
 & ACMAudio & 5.17 & 72.89 & 1.56 & 1.27 & \textbf{18.27} & \textbf{12.80} & \textbf{0.4778} & 33.86 & 3.63 \\
 & \textit{\hspace{0.5em}+ REPA} & \textbf{3.11} & \textbf{68.94} & \textbf{1.52} & \textbf{1.26} & 15.93 & 11.20 & 0.4942 & \textbf{34.89} & \textbf{4.35} \\
\bottomrule
\end{tabular}
\caption{Effect of REPA on \textit{VGGSound-test} across reference-audio conditions.}
\label{tab:repa-vgg}
\end{table*}

\begin{table}[t]
\centering
\small
\setlength{\tabcolsep}{2pt}
\begin{tabular}{lcccc}
\toprule
& \multicolumn{2}{c}{FoleyBench} & \multicolumn{2}{c}{VGGSound} \\
\cmidrule(lr){2-3} \cmidrule(lr){4-5}
Model & L-CLAP $\uparrow$ & MS-CLAP $\uparrow$ & L-CLAP $\uparrow$ & MS-CLAP $\uparrow$ \\
\midrule
ACMAudio         & \textbf{73.90} & \textbf{70.97} & \textbf{80.94} & \textbf{76.16} \\
\textit{\hspace{1em}+ REPA} & 72.08 & 68.87 & 78.99 & 74.23 \\
\bottomrule
\end{tabular}
\caption{Effect of REPA on reference adherence (CLAP similarity, \textit{Searched} scenario).}
\label{tab:repa-clap}
\end{table}

\section{Human Study}
\label{sec:human-study}

\subsection{Protocol Details}
\label{sec:human-protocol}

\paragraph{Stimuli.}
We consider two settings: \textit{Intraclass}, where the video and the reference audio come from different fine-grained categories within the same class (e.g., dubbing a Chihuahua video with a Doberman bark), and \textit{Interclass}, where they come from related but distinct classes (e.g., dubbing a cat video with a lion roar). Candidate video--reference pairs are drawn from the VGGSound test set and FoleyBench, then manually inspected by the authors and retained only if they satisfy all of the following criteria: (i) the target object is clearly visible in the video; (ii) the sound of the target object is clearly present in the audio; and (iii) the clip is free of confounding audio content such as human narration, laughter, or a dominant sound from another source (e.g., a dog video whose audio is dominated by birdsong). After filtering, we select 16 video--reference pairs for each setting (32 in total). Samples are generated without text prompts, so that any reference resemblance is attributable to the reference audio alone rather than to overlapping textual cues.

\paragraph{Participants and procedure.}
Twenty-one participants took part in the study. Participation was voluntary, and participants were compensated appropriately. Each participant rated all 32 video--reference pairs under all three models, along the three axes defined below, on a 5-point MOS scale, for a total of 96 ratings per participant. Samples were presented in a fixed order, with the three models' outputs randomly shuffled per sample so that model identity was not revealed to raters. This yields $21\times96=2{,}016$ ratings in total, i.e., $21\times32=672$ ratings per model.

\paragraph{Rating criteria.}
Each axis was accompanied by an explicit instruction:
\begin{itemize}
    \item \textit{Audio quality} (Qual): the technical quality of the audio itself (naturalness, clarity, and absence of artifacts), judged independently of the video and the reference.
    \item \textit{Temporal synchronization} (Sync): how well the timing of the sound events matches the visual events and motions in the video, regardless of what the sounds are.
    \item \textit{Reference similarity} (Sim): how closely the generated audio resembles the reference in acoustic character, such as timbre and sound identity; raters were instructed to judge the resemblance of the sound's character rather than exact reproduction, since the reference and the video depict different sources by design.
\end{itemize}

\paragraph{Statistics.}
Scores are reported as MOS with 95\% confidence intervals, with significance assessed by the Friedman test as in Table~\ref{tab:human_qual}, treating each (participant, video--reference pair) as a block: $n=336$ per setting (\textit{Intraclass}, \textit{Interclass}) and $n=672$ overall (\textit{Total}), per rating dimension.

\subsection{Per-Setting Objective Scores}
\label{sec:human-objective}
Table~\ref{tab:human-objective} reports objective reference-adherence (L-CLAP, MS-CLAP) and synchronization (DeSync) scores computed on the 32 human-study samples, split by setting. On synchronization, the objective scores mirror the perceptual results closely: ACMAudio attains the best DeSync in both settings by a clear margin, consistent with its lead on the Sync axis in Table~\ref{tab:human_qual}. For reference adherence, the objective and subjective measures agree less closely. Under \textit{Interclass}, ControlFoley edges out ACMAudio on L-CLAP (77.20 vs.\ 76.90), yet the subjective Sim ratings point the other way (3.45 vs.\ 3.61 in Table~\ref{tab:human_qual}). Under \textit{Intraclass}, AC-Foley receives the highest subjective Sim rating (3.32) despite leading on neither objective metric: it trails ACMAudio on L-CLAP (82.03 vs.\ 82.49) and records the lowest MS-CLAP of the three (77.68). Nevertheless, the overall trend is consistent between the two measures. Both objectively and subjectively, ACMAudio and ControlFoley clearly outperform AC-Foley in reference adherence overall: Total L-CLAP/MS-CLAP of 79.69/80.70 and 78.82/79.83 vs.\ 71.50/70.07, mirrored by Total Sim scores of 3.43 and 3.30 vs.\ 3.09.

The two settings also differ in difficulty. For the two models with meaningful \textit{Intraclass} synchronization (ControlFoley and ACMAudio), DeSync rises under \textit{Interclass}, reflecting the greater temporal mismatch the model must bridge when the reference comes from a related but distinct class; AC-Foley does not follow this pattern, but its \textit{Intraclass} DeSync (0.5063) already exceeds the other models' \textit{Interclass} scores, so a difficulty effect is hard to observe. Reference adherence shows no comparably uniform trend: objectively, L-CLAP drops for all three models under \textit{Interclass}, yet MS-CLAP rises for ACMAudio (80.47$\to$80.93); subjectively, Sim rises under \textit{Interclass} for both ControlFoley (3.14$\to$3.45) and ACMAudio (3.25$\to$3.61), falling only for AC-Foley (3.32$\to$2.85).

These discrepancies, both between the objective and subjective measures and among models whose confidence intervals overlap on this axis (Table~\ref{tab:human_qual}), suggest that reference similarity is inherently difficult to measure and to judge: resemblance can be read from timbre, event structure, or overall impression, and different measures weigh these differently. In contrast, for synchronization, the objective and subjective scores agree closely and the gaps between models are clear. This difference has a practical implication. Once models adhere to the reference to a broadly comparable degree, as ControlFoley and ACMAudio do here, synchronization is the axis that reliably separates them, and it is also the axis that RID degrades and our design aims to preserve.

\begin{table}[t]
\centering
\small
\setlength{\tabcolsep}{4pt}
\begin{tabular}{llccc}
\toprule
Setting & Model & L-CLAP$\uparrow$ & MS-CLAP$\uparrow$ & DeSync$\downarrow$ \\
\midrule
\multirow{3}{*}{Intraclass}
 & AC-Foley     & 82.03 & 77.68 & 0.5063 \\
 & ControlFoley & 80.44 & 80.13 & 0.2688 \\
 & ACMAudio         & \textbf{82.49} & \textbf{80.47} & \textbf{0.1500} \\
\midrule
\multirow{3}{*}{Interclass}
 & AC-Foley     & 60.97 & 62.45 & 0.4188 \\
 & ControlFoley & \textbf{77.20} & 79.53 & 0.4000 \\
 & ACMAudio         & 76.90 & \textbf{80.93} & \textbf{0.3500} \\
\midrule
\multirow{3}{*}{Total}
 & AC-Foley     & 71.50 & 70.07 & 0.4625 \\
 & ControlFoley & 78.82 & 79.83 & 0.3344 \\
 & ACMAudio         & \textbf{79.69} & \textbf{80.70} & \textbf{0.2500} \\
\bottomrule
\end{tabular}
\caption{Objective scores on the human-study samples.}
\label{tab:human-objective}
\end{table}

\section{Qualitative Analysis}
\label{sec:qualitative}

\subsection{Successful Transfers}
\label{sec:qual-success}
\begin{figure}[t]
\centering
\includegraphics[width=0.95\columnwidth]{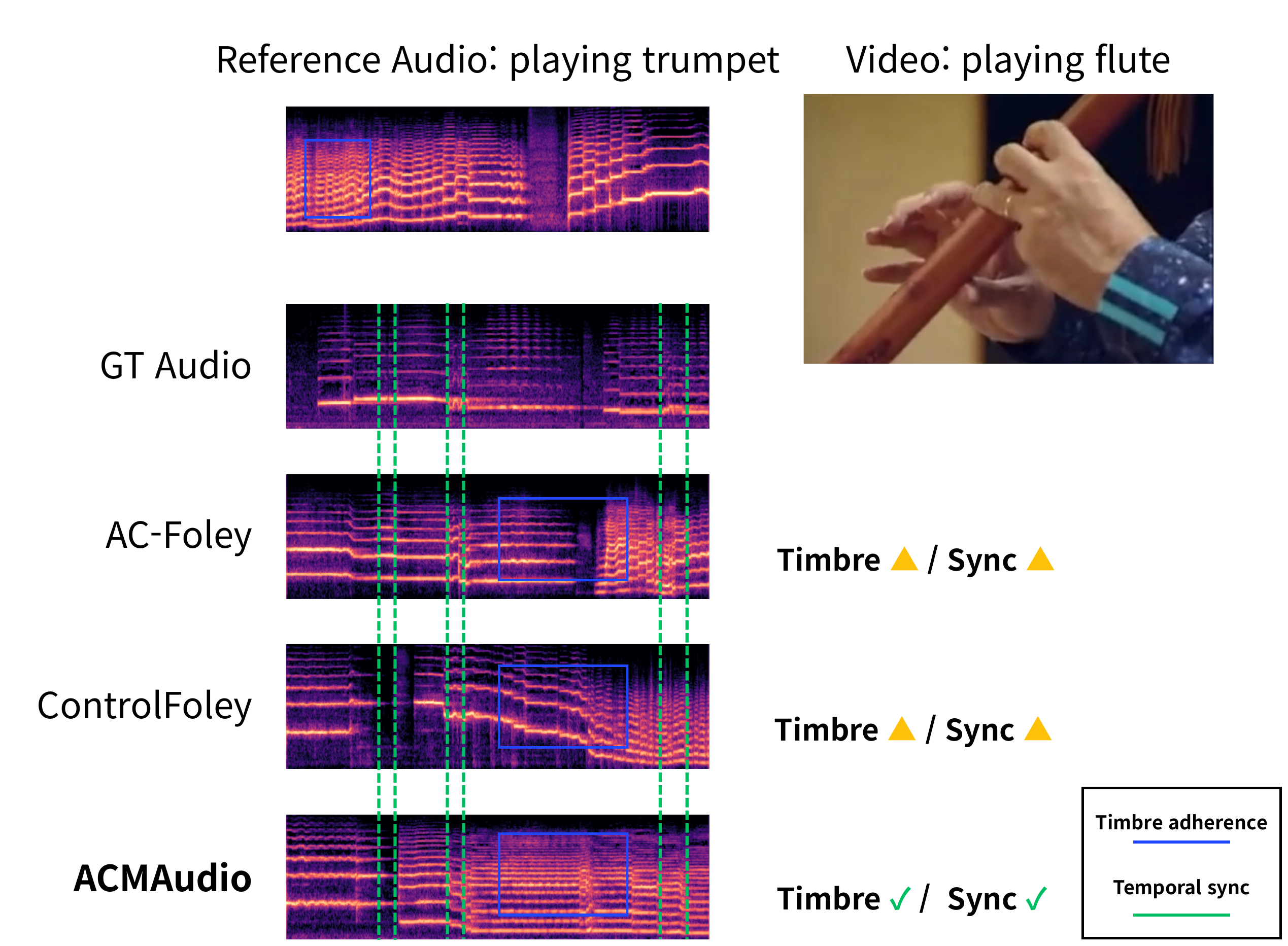}
\caption{Qualitative comparison on successful reference transfers.}
\label{fig:qual-success}
\end{figure}

Complementing the cat-to-lion case in Figure~\ref{fig:intro}, where the baselines fail outright on both axes, Figure~\ref{fig:qual-success} presents a case in which they succeed only partially: a flute-playing video dubbed with a trumpet recording as the reference. Green dashed lines mark the visual event onsets (note transitions, derived from the GT audio), and blue boxes highlight the characteristic timbre pattern of the reference, namely the dense harmonic stack with strong upper partials typical of brass instruments.

Both baselines exhibit partial failures on each axis. AC-Foley misplaces the final onset interval: the timing and extent of the event around the last green-marked region deviate subtly from the visual onsets. Its timbre transfer is also inconsistent: within the blue-boxed region, the generation initially follows the flute timbre of the GT audio and only switches to a trumpet-like harmonic structure midway through. ControlFoley shows a complementary failure profile: the sound event at the first green-marked interval is missing entirely, and while its generation attempts to adopt the trumpet timbre in the blue-boxed region, a clear residue of the original flute timbre remains. In contrast, ACMAudio produces sound events at every green-marked interval with onsets matching the visual timing, and the trumpet's harmonic character is consistently reflected throughout the clip, including the blue-boxed region. ACMAudio thus transfers the reference timbre while maintaining synchronization.

\subsection{Failure Cases: Acoustically Distant Transfer}
\label{sec:qual-failure}
\begin{figure}[t]
\centering
\includegraphics[width=0.95\columnwidth]{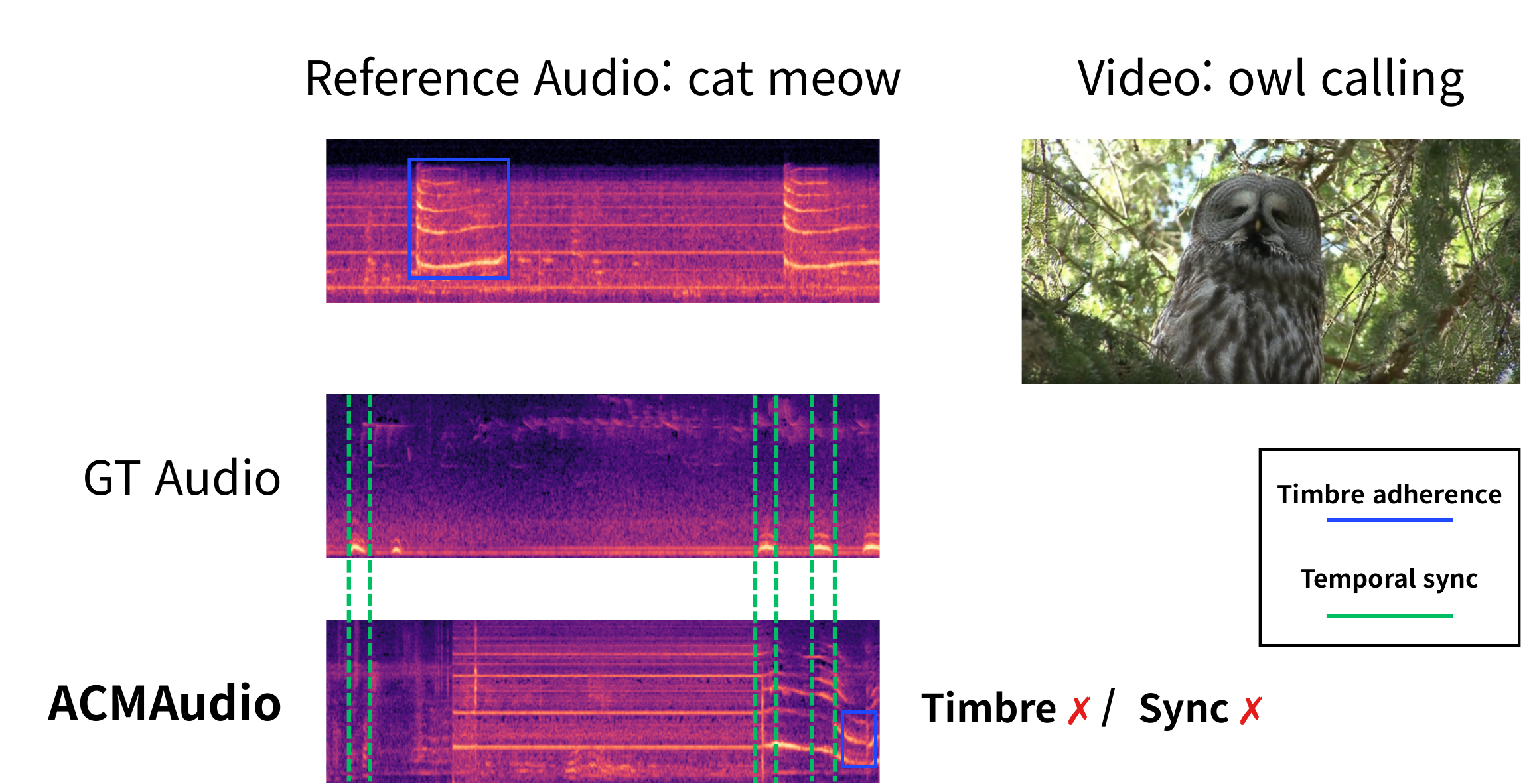}
\caption{Failure case on an acoustically distant transfer: an owl-calling video dubbed with a cat's meow as the reference. The reference carries a sustained, continuous vocalization (blue box, top), whereas the visual events demand short, transient calls (green dashed onsets in the GT audio). Our generation falls between the two: sustained harmonic tones absent from the GT dominate the clip, while the meow pattern of the reference appears only in a small, localized region (blue box, bottom). As a result, neither timbre adherence nor synchronization is achieved.}
\label{fig:qual-failure}
\end{figure}

Figure~\ref{fig:qual-failure} shows a representative failure: dubbing an owl-calling video with a cat's meow as the reference. The generation neither adheres to the reference timbre nor aligns with the visual onsets. The cause lies in the mismatch between the temporal characters of the reference and the target sound. A cat's meow is a sustained, continuous vocalization (the long harmonic region in the blue box), whereas the owl's calls are short, transient events, as shown by the narrow green-marked intervals of the GT audio. When the reference carries a temporal envelope that contradicts the structure demanded by the visual events, the model struggles to reconcile the two. This conflict is visible in the generated spectrogram: some regions follow the reference and exhibit sustained harmonic tones absent from the GT, while others follow the video and place transient events near the green-marked onsets. As a result, the generation satisfies neither condition, and both axes degrade. We observed the same behavior in informal tests beyond this example: when dubbing a vacuum-cleaner video with a dog's bark, all models, including ACMAudio and the baselines, produce unnatural results, e.g., barks relegated to a faint background layer or awkwardly triggered by the vacuum's motion. This suggests that transfers across fundamentally mismatched temporal envelopes remain an open challenge for reference-guided Foley in general, rather than a limitation specific to our design.

\section{Limitations and Future Directions}
\label{sec:limitations}
\paragraph{Residual RID.}
RID is mitigated but not eliminated. Even at our operating point, a gap remains between the no-reference and \textit{Searched} conditions (DeSync 0.4728 vs.\ 0.5095 on FoleyBench): injecting a reference itself still carries a nonzero synchronization cost. Aligned representations and the ATR shift the Pareto frontier to a more favorable region, but they do not remove the underlying trade-off; some interaction between the reference stream and the synchronization signal remains at every point on the frontier, including ours.

\paragraph{Acoustically distant references.}
As shown in Appendix~\ref{sec:qual-failure}, when the temporal envelope of the reference differs in kind from that of the visual events (continuous vs.\ transient), the transfer breaks down, degrading both reference adherence and synchronization. Our informal tests indicate that this failure is shared by the AC-V2A baselines we tested rather than specific to our design, but it nonetheless limits the creative transfers currently achievable when a sound designer deliberately seeks a timbre whose temporal character is far from the natural sound of the scene.

\paragraph{Future directions.}
Although our evidence is observational rather than mechanistic, the failure mode above suggests that the remaining obstacle may be the entanglement of timbre with the temporal envelope of the reference, rather than timbre extraction itself. Notably, the failure persists even for ControlFoley, which employs a dedicated timbre-conditioning pathway, so merely extracting a timbre representation appears insufficient when its temporal character conflicts with the visual events. One possible direction is to disentangle these factors, for example by conditioning on an envelope-invariant timbre representation and letting the video alone determine the temporal structure. Such disentanglement, combined with mechanisms that further close the residual RID gap, could enable reference-guided Foley to handle creative transfers between acoustically distant sounds. Another direction is to fuse the text and reference streams before the joint attention, instead of feeding them as separate streams.


\section{Dataset Licenses}
\label{sec:licenses}
The following datasets were used in this work, along with their
corresponding licenses:
\begin{enumerate}
    \item VGGSound \citep{chen2020vggsound}: released under the Creative Commons Attribution 4.0 International (CC-BY 4.0) license; the underlying videos are sourced from YouTube and remain subject to their original terms.
    \item AudioCaps \citep{kim2019audiocaps}: the captions are released under the MIT license; the audio originates from AudioSet, whose clips are sourced from YouTube and remain subject to their original terms.
    \item WavCaps \citep{mei2024wavcaps}: released for academic use only; the audio files follow the licenses of their respective sources (FreeSound, BBC Sound Effects, and AudioSet).
    \item Clotho \citep{drossos2020clotho}: audio files are under their corresponding Freesound licenses (mostly Creative Commons with attribution), specified per file in the dataset metadata; captions are under the Tampere University license (non-commercial with attribution).
    \item FoleyBench \citep{dixit2026foleybench}: Creative Commons Attribution-NonCommercial-ShareAlike 4.0 International (CC BY-NC-SA 4.0), intended for academic research purposes only.
\end{enumerate}

\section{Use of Large Language Models}
\label{sec:llm-usage}
Large language models (LLMs) were used as a writing and coding assistant in the preparation of this work: polishing the exposition of author-written text, assisting with \LaTeX{} formatting, and helping draft evaluation and analysis scripts. All research ideas, technical contributions, experimental designs, and results are the authors' own, and all LLM-assisted content was reviewed and verified by the authors. LLMs were not used to generate research ideas, experimental results, or related-work claims.

\end{document}